\documentclass[a4paper, 11pt]{article}

\usepackage[utf8]{inputenc}
\usepackage[T1]{fontenc}
\usepackage{fullpage}

\usepackage[dvipsnames, table]{xcolor} 
\usepackage{amsmath, amsthm, amssymb}
\usepackage{graphicx}
\usepackage{enumerate}
\usepackage{authblk}
\usepackage{thmtools}
\usepackage[colorlinks=true, citecolor=red]{hyperref}
\usepackage{float}
\usepackage[scr]{rsfso}
\usepackage{subcaption}

\usepackage[linesnumbered,ruled,onelanguage,vlined]{algorithm2e}
\usepackage{enumitem}
\usepackage{tikz}

\renewenvironment{abstract}
{\small\vspace{-1em}
\begin{center}
\bfseries\abstractname\vspace{-.5em}\vspace{0pt}
\end{center}
\list{}{
\setlength{\leftmargin}{0.6in}\setlength{\rightmargin}{\leftmargin}}\item\relax}
{\endlist}

\usepackage{comment}

\makeatletter
\@ifundefined{newcounteralias}{}{\renewcommand\thmt@autorefsetup{\@xa\def\csname\thmt@envname autorefname\@xa\endcsname\@xa{\thmt@thmname}}}
\makeatother

\declaretheorem[name=Theorem, numberwithin=section]{theorem}
\declaretheorem[name=Lemma, sibling=theorem]{lemma}

\declaretheorem[name=Conjecture, sibling=theorem]{conjecture}

\declaretheorem[name=Claim, sibling=theorem]{claim}

\declaretheorem[name=Remark, style=remark, sibling=theorem]{remark}

\declaretheorem[name=Question, style=remark, sibling=theorem]{question}

\def\cqedsymbol{\ifmmode$\lrcorner$\else{\unskip\nobreak\hfil
\penalty50\hskip1em\null\nobreak\hfil$\lrcorner$
\parfillskip=0pt\finalhyphendemerits=0\endgraf}\fi}

\newenvironment{claimproof}{\begin{proof}[Proof]}{\end{proof}}

\usepackage{cleveref}

\def\A{\mathcal{A}}  \def\I{\mathcal{I}} \def\B{\mathcal{B}}         \def\L{\mathcal{L}} 
 \def\N{\mathcal{N}}   

 \def\PP{\mathcal{P}} \def\Q{\mathcal{Q}} \def\R{\mathscr{R}} 

\def\sR{\mathscr{R}}  \def\T{\mathcal{T}}    \def\Ui{\mathring{U}} 

\def\S{\mathcal{S}} \def\W{\mathcal{W}}

\newcommand*{\cB}{\mathcal{B}}

\newcommand*{\cE}{\mathcal{E}}

\newcommand*{\cP}{\mathcal{P}}
\newcommand*{\cQ}{\mathcal{Q}}

\def\TT{\mathcal{T}} \def\VV{\mathcal{V}} \def\fa{\mathsf{order}}
\def\fb{\mathsf{zero}}
\def\fc{\mathsf{cover}}
\def\fd{\mathsf{floor}}

\def\fA{\mathsf{big}}
\def\fB{\mathsf{spec}}
\def\fC{\mathsf{kernel}}
\def\fD{\mathsf{r}}
\def\cn{\text{cn}} 
\def\Iint{I_{\mathsf{int}}}
\def\Itar{I_{\mathsf{tar}}}

\crefformat{citem}{#2\textcolor{red!85!black}{#1}#3}
\Crefformat{citem}{#2\textcolor{red!85!black}{#1}#3}
\crefname{claim}{claim}{claims}
\Crefname{claim}{Claim}{Claims}

\def\tw{\text{tw}} \def\pw{\text{pw}} \def\cn{\text{cn}}

\DeclareMathOperator{\TJISR}{TJ-ISR}

\let\le\leqslant
\let\ge\geqslant
\let\leq\leqslant
\let\geq\geqslant

\usetikzlibrary{intersections}
\usetikzlibrary{arrows}
\usetikzlibrary{arrows.meta}
\usetikzlibrary{shapes.arrows}

\usetikzlibrary{patterns}
\usetikzlibrary{patterns.meta}
\usetikzlibrary{calc}
\usetikzlibrary{fit}
\usetikzlibrary{backgrounds, trees, hobby}
\usetikzlibrary{positioning}
\usetikzlibrary{shapes.geometric}
\usetikzlibrary{decorations.pathreplacing}

\def\centerarc[#1](#2)(#3:#4:#5){ \draw[#1] ($(#2)+({#5*cos(#3)},{#5*sin(#3)})$) arc (#3:#4:#5) }
\def\nodearc(#1)(#2)(#3:#4)[#5](#6){ \node (#1) at ($(#2)+({#4*cos(#3)},{#4*sin(#3)})$) [#5] {#6}}
\def\nodeellipse(#1)(#2)(#3:#4:#5)[#6](#7){ \node (#1) at ($(#2)+({#4*cos(#3)},{#5*sin(#3)})$) [#6] {#7}}

\def\nodc(#1)(#2,#3)[#4, #5]{\node (o1) at (#2,#3) [circle, minimum size=3pt, scale = 0.6, fill=#4] {}; 
     \node (#1) at ($(#2,#3)+(0.005,-0.005)$) [circle, minimum size=12pt, line width=1.8, draw=#5] {} }

\def\nodcc(#1)(#2:#3)[#4,#5]{\node (#1_inner) at (#2:#3) [circle, minimum size=3pt, scale=0.6, fill=#4] {}; 
     \node (#1) at ($(#2:#3)+(0.005,-0.005)$) [circle, minimum size=12pt, line width=1.8pt, draw=#5] {};}
     
\pgfdeclarepattern{
  name=hatch,
  parameters={\hatchsize,\hatchangle,\hatchlinewidth},
  bottom left={\pgfpoint{-.1pt}{-.1pt}},
  top right={\pgfpoint{\hatchsize+.1pt}{\hatchsize+.1pt}},
  tile size={\pgfpoint{\hatchsize}{\hatchsize}},
  tile transformation={\pgftransformrotate{\hatchangle}},
  code={
    \pgfsetlinewidth{\hatchlinewidth}
    \pgfpathmoveto{\pgfpoint{-.1pt}{-.1pt}}
    \pgfpathlineto{\pgfpoint{\hatchsize+.1pt}{\hatchsize+.1pt}}
    \pgfusepath{stroke}
}
}

\tikzset{
  hatch size/.store in=\hatchsize,
  hatch angle/.store in=\hatchangle,
  hatch line width/.store in=\hatchlinewidth,
  hatch size=5pt,
  hatch angle=0pt,
  hatch line width=1pt,
}

\tikzset{
    dashone/.style={dash pattern=on 5pt off 15pt},
  }
  
\pgfdeclarelayer{background}
\pgfsetlayers{background,main}

\newcommand{\convexpath}[2]{
[   
    create hullnodes/.code={
        \global\edef\namelist{#1}
        \foreach [count=\counter] \nodename in \namelist {
            \global\edef\numberofnodes{\counter}
            \node at (\nodename) [draw=none,name=hullnode\counter] {};
        }
        \node at (hullnode\numberofnodes) [name=hullnode0,draw=none] {};
        \pgfmathtruncatemacro\lastnumber{\numberofnodes+1}
        \node at (hullnode1) [name=hullnode\lastnumber,draw=none] {};
    },
    create hullnodes
]
($(hullnode1)!#2!-90:(hullnode0)$)
\foreach [
    evaluate=\currentnode as \previousnode using \currentnode-1,
    evaluate=\currentnode as \nextnode using \currentnode+1
    ] \currentnode in {1,...,\numberofnodes} {
  let
    \p1 = ($(hullnode\currentnode)!#2!-90:(hullnode\previousnode)$),
    \p2 = ($(hullnode\currentnode)!#2!90:(hullnode\nextnode)$),
    \p3 = ($(\p1) - (hullnode\currentnode)$),
    \n1 = {atan2(\y3,\x3)},
    \p4 = ($(\p2) - (hullnode\currentnode)$),
    \n2 = {atan2(\y4,\x4)},
    \n{delta} = {-Mod(\n1-\n2,360)}
  in 
    {-- (\p1) arc[start angle=\n1, delta angle=\n{delta}, radius=#2] -- (\p2)}
}
-- cycle
}

\newcommand{\hobbyconvexpath}[2]{
[   
    create hobbyhullnodes/.code={
        \global\edef\namelist{#1}
        \foreach [count=\counter] \nodename in \namelist {
            \global\edef\numberofnodes{\counter}
            \node at (\nodename)
[draw=none,name=hobbyhullnode\counter] {};
        }
        \node at (hobbyhullnode\numberofnodes)
[name=hobbyhullnode0,draw=none] {};
        \pgfmathtruncatemacro\lastnumber{\numberofnodes+1}
        \node at (hobbyhullnode1)
[name=hobbyhullnode\lastnumber,draw=none] {};
    },
    create hobbyhullnodes
]
($(hobbyhullnode1)!#2!-90:(hobbyhullnode0)$)
\pgfextra{
  \gdef\hullpath{}
\foreach [
    evaluate=\currentnode as \previousnode using int(\currentnode-1),
    evaluate=\currentnode as \nextnode using int(\currentnode+1)
    ] \currentnode in {1,...,\numberofnodes} {
    \ifnum\currentnode=1\relax
    \xdef\hullpath{([closed=true]$(hobbyhullnode\currentnode)!#2!180:(hobbyhullnode\previousnode)$)
  ..($(hobbyhullnode\nextnode)!0.5!(hobbyhullnode\currentnode)$)}
    \else
    \xdef\hullpath{\hullpath
  ..($(hobbyhullnode\currentnode)!#2!180:(hobbyhullnode\previousnode)$)
  ..($(hobbyhullnode\nextnode)!0.5!(hobbyhullnode\currentnode)$)}
    \fi
    \ifx\currentnode\numberofnodes
    \else
    \xdef\hullpath{\hullpath
  ..($(hobbyhullnode\nextnode)!#2!-90:(hobbyhullnode\currentnode)$)}
    \fi
}
}
\hullpath
}

      \makeatletter
      \tikzset{
          v1/.style={
            circle, minimum size=3pt, scale=.65, fill,draw
          },
          vcol/.code args={#1/#2}{\tikzset{
                  v1,
                  fill=\graphcolor{#1},
                  draw=\graphcolor{#1},
              }
\def\temp{#2}\ifx\temp\@empty
              \else
                  \tikzset{
                      label={[text=\graphcolor{#1},label distance=-2.5pt]#2:$#1$}
                  }
              \fi
          },
          vcol/.default=1/
      }
      \makeatother
      \tikzstyle{v1transp}=[circle, minimum size=3pt, scale=.75, line width=1, fill=black!15, draw=black!15]
      \tikzstyle{v2}=[circle,draw, minimum size=12pt, line width=2]
      \tikzstyle{edge}=[line width=.9]
      \tikzstyle{edgetransp}=[line width=.9, draw=black!15]      
      \makeatletter
      \tikzset{
          ecol/.code args={#1}{\tikzset{
                  line width=2.4,
                  draw=\graphcolor{#1}
              }
          },
          ecol/.default=1/
      }
      \makeatother
      \tikzset{
        fleche/.style={
          line width=2, arrows = {-Latex[width=8pt, length=6pt]}
        },
        bifleche/.style={
          line width=2,  arrows={Latex[width=8pt, length=6pt]-Latex[width=8pt, length=6pt]}
          }
      }
      \tikzstyle{labell}=[text opacity=1, scale =1]

\definecolor{SaGrey}{HTML}{a9a9a9}
\definecolor{SaOrange}{HTML}{f58231}
\definecolor{SaBlue}{HTML}{4363d8}
\definecolor{SaRed}{HTML}{e6194B}
\definecolor{SaLavender}{HTML}{dcbeff}
\definecolor{SaBrown}{HTML}{9A6324}
\definecolor{SaGreen}{HTML}{3cb44b}
\definecolor{SaTeal}{HTML}{469990}
\definecolor{SaBeige}{HTML}{fffac8}
\definecolor{SaMarron}{HTML}{800000}
\definecolor{SaMint}{HTML}{aaffc3}
\definecolor{SaNavy}{HTML}{000075}
\definecolor{SaWhite}{HTML}{ffffff}
\definecolor{SaYellow}{HTML}{ffe119}
\definecolor{SaPurple}{HTML}{911eb4}
\definecolor{SaPink}{HTML}{fabed4}
\definecolor{SaOlive}{HTML}{808000}
\definecolor{SaCrimson}{HTML}{A11234}
\definecolor{SaGold}{HTML}{e5ca16}

\newcommand{\colora}{SaGrey}
\newcommand{\colorb}{SaBlue}
\newcommand{\colorc}{SaBrown}
\newcommand{\colord}{SaOrange}
\newcommand{\colore}{SaCrimson}
\newcommand{\colorf}{SaGreen}
\newcommand{\colorg}{SaLavender}
\newcommand{\colorh}{SaRed}
\newcommand{\colori}{Violet}

\def\graphcolor#1{\ifcase#1
    \or \colorg
    \or \colord
    \or \colorb
    \or \colorf
    \or \colore
    \or \colorc
    \or \colorh
    \else \colora
    \fi
}

\newcommand{\colnameb}{\textcolor{\colorb}{blue}}

\newcommand{\colnamed}{\textcolor{\colord}{orange}}
\newcommand{\colnamee}{\textcolor{\colore}{red}}

\newcommand{\colnameg}{\textcolor{\colorg!85!black}{violet}}

\newcommand{\colnamei}{\textcolor{\colori}{violet}}

\title{Linear and polynomial kernels for Independent Set Reconfiguration in sparse graphs}

\author[1]{Nicolas Bousquet}
\author[1]{Lucas De Meyer}
\author[1]{Théo Pierron}

\affil[1]{Univ. Lyon, Université Lyon 1, LIRIS UMR CNRS 5205, F-69621, Lyon, France}

\date{\today}

\begin{document}

\maketitle
\begin{abstract}
Given two independent sets of size $k$, viewed as tokens on the vertices of a graph $G$, the \textsc{Independent Set Reconfiguration} problem asks whether it is possible to transform one into the other by moving a token at a time so that the intermediate positions of the tokens always induce an independent set. We investigate the Token Jumping variant, where there are no further restriction on how the tokens move. We consider here the problem under a parameterized complexity lens, using $k$ as a parameter. 

Even if FPT algorithms are known for classes as large as $K_{t,t}$-free graphs, very little is known on its kernelization aspects beyond a recent linear kernel on planar graphs due to Bousquet and Cranston. We exhibit a linear kernel on graphs of bounded pathwidth and treewidth, paving the way for designing kernels on classes of graphs excluding some minor. Along the way, we isolate useful intermediate statements (which hold on generic graph classes) allowing us to reprove in a few lines a polynomial kernel on graphs without $K_{t,t}$ as a subgraph, while improving its size to $O(k^{3t})$. 
\end{abstract}

\section{Introduction}

The \emph{combinatorial reconfiguration} framework aims at investigating algorithmic and structural aspects of solution spaces. For example, given an instance of some problem $\Pi$ along with two feasible solutions $\Iint$ and $\Itar$, called the \emph{source} and \emph{target} feasible solutions, the goal is to decide whether one can transform $\Iint$ into $\Itar$ via a sequence of feasible solutions for which consecutive solutions differ by an elementary operation. 
Reconfiguration problems arise in various fields such as combinatorial games, computational geometry, robotics, random sampling, and enumeration to name a few. This framework has been extensively studied for various rules and types of problems in the last twenty years. 
The surveys~\cite{Nishimura17,van2013complexity,BMNS-survey} give a more complete overview of the field. 
In this paper we focus on transformation between independent sets on graphs. This study was initiated in~\cite{HD} and motivated by 
planning motion of robots~\cite{HSS-robot}.

Given a simple undirected graph $G$, a subset $X$ of $V(G)$ is \emph{independent} if vertices of $X$ are pairwise non-adjacent. Finding an independent set of a prescribed size given an input, known as the {\sc Independent Set} problem,
is a fundamental problem in algorithmic graph theory which is known to be NP-complete.  Furthermore, this problem is
not approximable within a factor of $O(n^{1-\varepsilon})$, for any $\varepsilon > 0$, unless P $=$ NP~\cite{Zuckerman07}. 
For a parameterized perspective, the problem remains W[1]-hard (parameterized by the size of the solution) even on very restricted graph classes such as $C_4$-free graphs~\cite{BonnetBCTW20}.

In this paper, we view an independent set as a collection of tokens placed on vertices, where no two tokens are adjacent.
In this paper, we focus on the  {\sc Token Jumping} (TJ) model, introduced by Kami\'{n}ski et al.~\cite{KaminskiMM12}, where a single \emph{reconfiguration step} consists of first removing a token on some vertex $v$ and adding it back on any other vertex $w$, as long as no two tokens become adjacent. We say that the token initially on $v$ \emph{jumps} from $v$ to $w$. In other words, we say that two independent sets $I,J$ are \emph{adjacent} if $|I \setminus J|=|J \setminus I|=1$.
In the {\sc Token Jumping Independent Set Reconfiguration} problem (abbreviated as $\TJISR$), we are given a graph $G$ and two independent sets $\Iint$ and $\Itar$ of $G$. Our goal is to determine whether there exists a sequence of reconfiguration steps (called a \emph{reconfiguration sequence}) that transforms $\Iint$ into $\Itar$.

The $\TJISR$ problem has received considerable attention. Hearn and Demaine proved that the problem is PSPACE-complete even restricted to planar graphs of maximum degree $3$~\cite{HD} and Wrochna proved that it remains PSPACE-complete even restricted to graphs of bounded bandwidth~\cite{Wrochna18}. On the positive side, this problem can be decided in polynomial time in certain restricted graph classes, such as line graphs and some of their extensions~\cite{BonsmaKW14,BartierBM24} and even-hole
free graphs (for this latter class,~\cite{KaminskiMM12} gave a linear-time algorithm). The complexity of the problem remains unknown even on very simple graph classes such as outerplanar graphs or treewidth $2$ graphs.
The hardness of the problem motivates studying the problem from a parameterized perspective.

\paragraph*{Parameterized Algorithms.}
A problem $\Pi$ is \emph{FPT} (fixed-parameter tractable) parameterized by a parameter $x$ if there exists a function $f$ and a polynomial $P$ such that for every instance $\mathcal{I}$ of $\Pi$ of size $n$ for which parameter $x$ has value $k$, the problem can be decided in time $f(k) \cdot P(n)$. For a decidable problem, one can easily prove that the existence of an FPT algorithm is equivalent to the existence of a \emph{kernel} of size $g(k)$ (for some function $g$), which is an algorithm that provides in polynomial time an \emph{equivalent instance}\footnote{That is an instance which is positive if and only if the original instance also is.} of size $g(k)$. Even if a simple folklore result ensures that the existence of an FPT algorithm is equivalent to the existence of a kernel, the size of the provided kernel is not polynomial in $k$. A kernel is \emph{polynomial} (resp. \emph{linear}) if $g$ is a polynomial (resp. linear) function. To say it differently, a problem $\Pi$ has a polynomial kernel if there exists a polynomial-time algorithm that reduces the instance into an equivalent instance of size $Poly(k)$.
All along this paper, the parameter $k$ will always denote the size of the solution.

\textsc{Independent Set} is known to be W[1]-complete\footnote{Under FPT $\neq$ W[1], a W[1]-hard problem does not admit any FPT algorithm.} on general graphs~\cite{DowneyF95} but admits FPT algorithms on quite generic classes such as $K_{r,r}$-free 
graphs and even semi-ladder-free graphs~\cite{dreier2026parameterized}. For sparser graph classes, such as minor-closed graph classes, the existence of a linear kernel is trivial since the average degree is bounded and every large enough linear-sized graph admits an independent set of size $k$.
Its reconfiguration counterpart, $\TJISR$ is also W[1]-hard (actually is it XL-complete\footnote{Very informally, XL can be seen as a parameterized analogue of the class L. In particular, XL-completeness implies $W|1]$-hardness.}~\cite{BodlaenderGS26}) parameterized by the size $k$ of the independent sets. However these hardness proofs rely on dense gadgets. One can naturally wonder what happens when if we consider more structured or sparse graphs.

In~\cite{IKO}, Ito et al. showed that the $\TJISR$ problem is FPT parameterized by $k$ on planar graphs, and even on $K_{3,r}$-free graphs, \emph{i.e.}, graphs containing no copy of
$K_{3,r}$ as a subgraph.
This result has been generalized to nowhere dense graphs~\cite{LokshtanovMPRS18} and $K_{r,r}$-free 
graphs~\cite{BousquetMP17}. For a thorough history of parameterized aspects of independent set reconfiguration, we refer the reader to~\cite{BMNS-survey}.

Although the parameterized behavior of $\TJISR$ is now well explored, its kernelization counterpart remains poorly understood. 
Even beyond $\TJISR$, a deep understanding of kernelization aspects of reconfiguration problems remains elusive. Cranston, M\"{u}hlenthaler, and Peyrille~\cite{CMP24+} proposed a quadratic kernel for planar graphs, recently improved by Bousquet and Cranston into a linear one~\cite{BousquetC26}. Beyond these results on planar graphs (which also hold for $K_{3,t}$-minor-free graphs and then graphs embedded on surfaces) very little is known on the kernelization of Independent Set Reconfiguration even for graphs of bounded pathwidth or treewidth for instance.

\paragraph*{Our results I - Generalizing and simplifying proof techniques.} 

A natural extension of planar graphs is the class of $H$-minor-free graphs for some graph $H$. The Structure Theorem of Robertson and Seymour~\cite{RobertsonS03_XVI} ensures that $H$-minor-free graphs can be built by clique sums of graphs of bounded genus with a constant number of apices and vortices. We will not define formally vortices, apices and clique sums but, (i) the addition of clique sums extends bounded treewidth graphs and, (ii) vortices naturally extends bounded pathwidth graphs (pathwidth and treewidth will be formally defined in Section~\ref{sec:prelim}).  
So in order to obtain polynomial (or linear) kernels for more general minor-closed graph classes, we need to understand better these two simpler graph classes of bounded treewidth and pathwidth graphs which are already interesting on their own right. The existence of polynomial kernels (for a universal constant) was not known for bounded pathwidth or treewidth graphs before this work. 
The linear kernel on planar graphs of Bousquet and Cranston~\cite{BousquetC26} is heavily based on the fact that the graphs are $K_{3,t}$-minor free and the design of linear kernels, even for $K_{4,t}$-minor free graphs is a challenging problem. In particular, Bousquet and Cranston~\cite[Question 3]{BousquetC26} left open the existence even of a polynomial kernel for bounded treewidth graphs which we resolve in a strong sense in this article: a linear kernel exists.

Before stating formally our results, let us explain the proof technique, introduced in~\cite{IKO}, used in most of the previous papers which study $\TJISR$ from a parameterized perspective. And let us explain what are the limits towards the discovery of polynomial and linear kernels for $\TJISR$. 
Let $\Iint,\Itar$ be two independent sets of size $k$ of a graph $G$. We consider the set $X= \Iint \cup \Itar$ and consider the set of \emph{classes} of vertices in $V \setminus X$ which have the same neighborhood in $X$. Since $G$ is planar (and actually belongs to a bounded expansion graph class), the number of distinct classes is linear in the size of $X$. The proof then separates classes $C$ depending on their neighborhood in $X$: we say that $C$ is a \emph{$r$-class} (resp $r^+$, $r^-$-class) if $|N(C) \cap X|$ is (resp. at least, at most) $r$.
Since a planar graph is $K_{3,3}$-free, every $3^+$-class has size at most $2$. In order to get a quadratic kernel, it is then enough to prove that every $2^-$-class has linear size. The argument for $0$ and $1$-classes is actually quite simple: since $G$ is $4$-colorable, then if a $1^-$-class contains at least $4k$ vertices, it contains an independent set of size $k$ and one can remark that we can simply greedily project $\Iint$ and $\Itar$ onto that independent set while keeping an independent set all along (if it is a $1$-class we simply have to pay attention at the first vertex we project). Our first contribution, that we will be used intensively as a black-box in the different proofs of the paper is to prove that we can actually reduce this size: for any graph class with linear neighborhood complexity and whose size is large enough compared to $k$ then if a $1^-$-class is larger than a constant then we can remove a vertex of the graph without modifying the existence of a transformation. More formally, we prove that the following holds:

 \begin{lemma}[Simplified statement of Lemma~\ref{lem:yesinstance_upd}] \label{lem:yesinstance}
 Let $G$ be a $K_r$-minor-free graph, and let $\Iint$ and $\Itar$ be two independent sets of $G$, each of size $k$.
 
    There exist constants $\fa(r), \fb(r)$ such that if $G$ has at least $\fa(r) \cdot k$ vertices and contains an $1^-$-class of size at least $\fb(r)$, then $(G, \Iint, \Itar)$ is a yes-instance.
 \end{lemma}

The exact statement holds on more general graph classes and only uses linear neighborhood complexity and bounded degeneracy (and then holds for any bounded expansion graph class). To conclude the proof on planar graphs, one can remark that, every vertex not in $\Iint\cup\Itar$ has at most $2$ neighbors in each $2$-class. In particular, if there is a transformation from $\Iint$ to $\Itar$ that uses a vertex of a $2$-class $C$, and if we consider the independent set $\Iint'$ (resp. $\Itar'$) just before (resp. after) the first (resp. last) time a token is placed on $C$, $\Iint'\cup \Itar'$ have at most $4k$ neighbors in $C$. Removing these neighbors yields a $0$-class for $\Iint' \cup \Itar'$. If $C$ is big enough, this $0$-class is big enough to guarantee the existence of a transformation from $\Iint'$ to $\Itar'$ (and then from $\Iint$ to $\Itar$) even when a vertex of $C$ is removed. Since a vertex of $C$ can safely be removed if there is no transformation using a vertex of $C$, that allows to reduce the size of $2$-classes. 

If we want to extend this result to graph classes beyond $K_{3,t}$-free graphs, it is not that simple. For instance in $K_{t,t}$-free graphs, it is easy to deal with classes with at least $t-1$ neighbors in $\Iint \cup \Itar$ and classes with at most one neighbor in $\Iint \cup \Itar$ as we did before. Using a novel and very simple lemma based on the application of a (simplified but) weaker version of~\Cref{lem:yesinstance}, we can prove that the size of $(r-1)$-classes are at most $k$ times larger than the size of $r$-classes.

\begin{lemma}[Informal statement used in Theorem~\ref{lem:r+1_to_r}]\label{lem:inf_r+1tor}
Let $\mathcal{C}$ be a class of graphs such that the chromatic number of every $n$-vertex graph $G \in \mathcal{C}$ is at most $n^{1-1/c}$. Let $G \in \mathcal{C}$ and $\Iint,\Itar$ be two independent sets of size $k$ and let $X$ containing $\Iint \cup \Itar$. Then if every $r$-class (w.r.t. $X$) has size at most $k^d$ for some constant $d$ then we can find in polynomial time an irrelevant vertex\footnote{A vertex is called \emph{irrelevant} if its deletion does not affect the existence of a transformation. In particular, an irrelevant vertex can be safely removed from the graph.} in any $r-1$-class of size at least $\Omega(k^{\max(d+1,c)})$.
\end{lemma}

Using a variant of Lemma~\ref{lem:yesinstance} and Lemma~\ref{lem:inf_r+1tor} we can reprove in a few lines the main result of~\cite{BousquetMP17} that ensures $\TJISR$ is FPT on graphs that forbid $K_{t,t}$ as a subgraph. Our proof is much shorter, less technical and provides a better and more explicit kernel:

\begin{theorem}[Bousquet, Mary, Parreau~\cite{BousquetMP17}, Theorem~\ref{thm:Ktt}]
    $\TJISR$ admits a kernel of size $O(k^{3t})$ on $K_{t,t}$-free graphs. 
\end{theorem}

As we mentioned earlier, one of our goals is to extend the results on planar graphs and graphs embedded on surfaces to minor-closed classes. Since minor-closed graph classes have linear neighborhood complexity (being of bounded expansion), the previous result directly provides a $O(k^{|H|})$ kernel. One can naturally wonder if that constant can be decreased and in particular if we can instead obtain a kernel of size $O(k^c)$ for some universal constant $c$. In particular, nothing prevents the existence of a linear kernel. 
To tackle the question, we considered more carefully the structure theorem of minor-closed classes.

In order to extend more globally our results towards $H$-minor-free graphs, we need to understand better what happens for vortices and clique-sums. In particular, vortices and their incident faces contain the class of graphs of bounded pathwidth and clique-sums of graphs generalizes tree-decomposition and bounded treewidth graphs. So, in order to extend our results towards $H$-minor-free graphs, we need to understand better the behavior of $\TJISR$ on bounded pathwith and treewidth graphs. The main contributions of our paper consist in proving that, for these two graph classes, $\TJISR$ admits a linear kernel.

\paragraph*{Our results II - Pathwidth and treewidth}

In order to get a linear kernel, Bousquet and Cranston~\cite{BousquetC26} proved that the union of the $2$-classes can be made linear. Let us explain briefly their technique in a nutshell (and simplify it a bit using our Lemma~\ref{lem:yesinstance}). First, Lemma~\ref{lem:yesinstance} shows that if the graph is large enough, then if a $1^-$-class has size at least $\fb$ then there exists a transformation from $\Iint$ to $\Itar$. So the union of the $1^-$-classes has linear size. So, to conclude, we simply have to prove that every $2$-class $C$ can be reduced to a set of constant size, reusing Lemma~\ref{lem:yesinstance} to conclude. 

Unfortunately, this technique dramatically fails when we try to generalize further, even to $K_{4,t}$-minor-free graphs one which it is not clear how we can reduce $3$-classes to constant sets. However, using a different argument and using the full power of Lemma~\ref{lem:yesinstance} we succeeded in proving that the following holds:

\begin{theorem}[Informal statements of~\Cref{thm:pw} and~\Cref{thm:tw}]
    $\TJISR$ admits a linear kernel parameterized by $k$ on bounded pathwidth and on bounded treewidth graphs.
\end{theorem}

This answer in a strong sense to Question 3 of~\cite{BousquetC26} which asked for a polynomial kernel.
Even if the existence of a linear-sized independent set in a bounded treewidth graph implies the existence of a linear kernel for bounded pathwidth we have decided to state the pathwidth proof in Section~\ref{sec:pw}, and defer to the appendix the treewidth. This is motivated by pedagogical reasons since the treewidth proof is based on a refined and trickier version of the pathwidth argument. We think that explaining first the ideas for pathwidth can be helpful for the reader. 

Let us sketch the proof of the bounded pathwidth result (a more detailed outline will be given at the beginning of Section~\ref{sec:pw}). First, instead of considering the graph classes with respect to $\Iint \cup \Itar$, we will instead consider classes with respect to a superset $X$ of it, a technique that had already been used for instance in~\cite{BousquetMP17}. 

Second, since we can compute an approximate path decomposition in polynomial time, instead of considering neighborhoods in $X$ as in the planar proof, we will instead cut the path decomposition into regions where each part contains the same subset of vertices of $X$. Since the decomposition is a path, the number of such regions is $O(|X|)$. Then we have to distinguish two cases depending on whether each of the bags in each of these parts can be covered by a constant number of vertices of $V \setminus X$ or not. In that first case, we add all these covering vertices to $X$. Since we add a constant number of vertices per regions, the size of $X$ is only multiplied by a constant. After this process, the minimum width of all the new regions increased by one. Since, by definition of pathwidth, regions have width at most $\pw+1$, we cannot repeat this argument indefinitely. 

So we can assume that, at some point, one of the regions must has a large covering number. In that case, we can find an irrelevant vertex in such a large enough (but constant) region.
One of the key argument of the proof is the following property $(\star)$: if there exists a small number of vertices whose neighborhoods contain all the interior vertices\footnote{\emph{Interior vertices} are the vertices which do not belong to bags at the border of $R$. The vertices which belong to the bags of the border of the region are the \emph{border vertices}.} of some region $R$, then there exists a small (though slightly larger) number of vertices whose bags cover the whole region $R$. In other words, in bounded pathwidth graphs, one can extend a small set dominating the interior of $R$ into a (still) small set of vertices intersecting every bag of $R$.

Consider a shortest transformation that puts a vertex in the interior of a region $R$ and let us denote by $J$ the independent set just before we can put a token in the interior of $R$. Since the bags of $R$ cannot be covered with a small number of vertices, a minimum dominating set of $R$ is large. Since the border of $R$ contains two bags, hence at most $2\pw{}+2$ vertices, a lot of vertices of $R$ are not in the neighborhood of $J$. We would then like to use Lemma~\ref{lem:yesinstance} to conclude. Unfortunately that does not directly work since vertices in the same region have the same vertices of $X$ in their bags but do not necessarily have the same neighborhood in $X$. In particular, there might be a unique vertex of $R$ which can be added in $R$ from $J$ because the other vertices of $X \cap J$ could dominate all the interior of $R$, preventing us to use Lemma~\ref{lem:yesinstance}. 

To overcome this issue, we define small and big classes for the interior vertices of $R$ depending on how many vertices are needed to dominate that class in $R$. If all the classes are small, then we have a small number of vertices covering all the bags of $R$. Otherwise, there exist big classes and we can prove that, using Lemma~\ref{lem:yesinstance}, that we can remove any vertex of a big class.

In order to extend the result to bounded treewidth graphs, we had to overcome several obstacles.
The first obstacle is that we use, in the pathwidth proof, the fact there are $O(\pw)$ vertices in the border of each region $R$ (since each region is a path, it only has two bordering bags). 
This property is not true anymore in bounded treewidth graphs since we have a branching structure. However, in total, the number of vertices which belong to border bags of the decomposition is still $O(|X|)$ since the total number of borders is still $2|X|$. That makes our approach much harder since constant covering number might not be sufficient anymore. 
The second and main obstacle is that the core property $(\star)$ does not hold anymore: we might have a small number of vertices whose neighborhoods contain all the vertices in the region but we might still need a large number of vertices to cover all the bags in the region. This prevents us to use the win-win strategy of pathwidth (small covering of the bags vs large minimum dominating set) and forces us to propose another more complicated argument based on iterative extraction to conclude that if the class is too large, we can find an irrelevant vertex in it.

We hope that the pathwidth and treewidth results, together with the known linear kernel on surfaces of bounded genus~\cite{BousquetC26}, will pave the way towards the design of a polynomial, or linear, kernel for $H$-minor-free graphs. We conjecture that the following holds: 

\begin{conjecture}
    $\TJISR$ admits a linear kernel of size $O(f(t) \cdot k)$ on $K_{t,t}$-minor-free graphs.
\end{conjecture}

It is easy to prove that using \Cref{lem:inf_r+1tor}, the addition of $a$ apices to $K_{3,r}$-minor-free graphs preserves the existence of polynomial kernel. A simple argument, which we do not include in this extended abstract, permits to reduce the size of the kernel to $O_a(k^3)$. 
Things turned out to be more complicated than expected when we try to add vortices and clique-sums. As we mentioned earlier, vortices naturally extends bounded pathwidth graphs. Unfortunately, since the face on which the vortex is attached might contain lots of chords, we cannot ensure that the face plus its attached vortex has bounded pathwidth. Finally, the kernel for treewidth uses deeply the fact that the bags have bounded size and not only their adhesions, which prevented us to handle clique-sums.

\paragraph*{Further work}

For wider classes of graphs, the existence of linear kernels is more elusive. \Cref{lem:yesinstance}, which is at the core of all our proofs, holds for very generic graph classes beyond minor-free classes and one can then hope to use our result there, for instance in classes of bounded expansion which have linear neighborhood complexity. In the case of $K_{t,t}$-free graphs, \Cref{lem:yesinstance} does not apply as the condition of \Cref{lem:yesinstance_Kl} implies (in particular) that any large enough set contains an independent set of linear size which is false for $K_{t,t}$-free graphs.  We nevertheless succeed to find a $O(k^{3t})$ kernel in this case, and leave open the existence of a polynomial kernel whose exponent is independent of $t$, whose proof would probably require new tools.

\begin{question}
Does $\TJISR$ admit a $O_t(k^c)$ kernel for an absolute constant $c$ on $K_{t,t}$-free graphs?
\end{question}

\noindent
\textbf{AI Disclaimer}
All the research and writing of this paper was performed without any AI.

\section{Preliminaries}\label{sec:prelim}

A graph is \emph{$d$-degenerate} if, for every non-empty subgraph $H$ of $G$, there exists a vertex $v$ of $H$ such that its degree in $H$ is at most $d$. 
Note that every subgraph $H$ of $G$ contains at most $d \cdot (|V(H)| -1)$ edges. In particular, every $d$-degenerate graph is $K_{d+1,d+1}$-free.

Let $G$ be a graph and $X,V$ be two set of vertices.
A \emph{(neighborhood) class} of $X$ in $V$ is a subset of vertices of $V$ such that their neighborhood is the same in $X$. A \emph{$d$-class} of $X$ in $V$ is a neighborhood class of $X$ in $V$ whose neighborhood in $X$ has size $d$. We denote by $C_{\leq 1}(X)$ (or simply $C_{\leq 1}$ if $X$ is clear from context) all the vertices of $V \setminus X$ with at most one neighbor in $X$. 

Let $r$ be an integer.
We define the \emph{$1$-neighborhood complexity} of a graph $G$ as follows:
\begin{align}
    \nu(G) = \underset{\emptyset \neq X \subseteq V(G)}{\max} \ \frac{| \{ N_G[v] \cap X, \ v \in V(G) \} |}{ |X| }
\end{align}
Informally, for every subset $X$ of vertices, the $1$-neighborhood complexity is the maximum number of distinct closed neighborhoods classes of $X$ relative to its size\footnote{Note that neighborhood complexity is usually defined as a function of the size of $X$ rather than a constant, but this definition is enough in this paper.}. We say that a class $\mathcal{C}$ has \emph{linear neighborhood complexity} if there exists a constant $C$ such that, for every graph $G \in \mathcal{C}$, we have $\nu(G) \le C$. All the bounded expansion graph classes (and in particular minor-free graph classes) have linear neighborhood complexity~\cite{ReidlSS19}.

\paragraph{Treewidth.}
A \emph{tree-decomposition} of a graph $G$ is a pair $(\TT, \B)$ where $\TT=(\VV,\cE)$ is a tree of index \emph{nodes}, $\B= (B_a)_{a \in \VV}$ is a family of subsets of $V(G)$ assigned to these nodes, called \emph{bags}, such that:
\begin{itemize}
    \item[(i)] every vertex of $G$ belongs to at least one bag of $\B$,
    \item[(ii)] for every edge $uv$ of $G$, at least one bag contains both $u$ and $v$, 
    \item[(iii)] for every vertex $v$ of $G$, the set of nodes $a$ such that $v \in B_a$ induces a subtree of $\TT$, denoted by $\TT_v$.
\end{itemize}
The \emph{width of a tree-decomposition} $(\B, \TT)$ of a graph $G$, is defined as the maximum size of a bag of $\B$, minus one. 
The \emph{treewidth} $\tw(G)$ of a graph is then the minimum width over all tree-decompositions of $G$.

A \emph{path-decomposition} of a graph $G$ is a tree-decomposition $(\B, \PP)$ such that the underlying tree $\PP$ is a path.  
Similarly to treewidth, we define the \emph{pathwidth} $\pw(G)$ of a graph $G$ as the minimum width over all path-decompositions of $G$. 
Since all path-decompositions are tree-decompositions, we have $ \tw(G) \leq \pw(G)$.

\section{Degenerate \textsf{yes}-instances}\label{sec:yes}

This section is dedicated to the proof of \Cref{lem:yesinstance}.
Actually, we prove a slightly stronger lemma which will be more convenient to use later in the paper.

\begin{lemma}\label{lem:yesinstance_upd}
 Let $\nu > 0$, $d>1$, and $G$ be a $d$-degenerate graph with neighborhood complexity at most $\nu$, and let $\Iint$ and $\Itar$ be two independent sets of $G$, each of size $k$.
    There exist constants $\fa(d,\nu), \fb(d,\nu)$ such that if $G$ has at least $\fa(d,\nu) \cdot k$ vertices and contains a subset $S$ of size at least $\fb(d,\nu)$ where $N[S] \cap \Iint$ and $N[S] \cap \Itar$ contains at most one vertex,  then $(G, \Iint, \Itar)$ is a yes-instance.
\end{lemma}

\begin{proof}
    We set:
    \begin{align*}
    \fb(d,\nu) &:= d \cdot (\nu+ 2d) \cdot (d+1)    &\fa(d,\nu) := \fb(d,\nu)  + 2 \cdot  d \cdot \nu + 2.   
    \end{align*}
    Suppose that $G$ contains at least $\fa(d,\nu) \cdot k$ vertices and a subset $S$ vertices of size at least $\fb(d,\nu)$, such that $N[S] \cap \Iint$ and $N[S] \cap \Itar$ contain at most one vertex.
    Let $X := \Iint \cup \Itar$. 
    The goal of the proof consists in showing that both $\Iint$ and $\Itar$ can be transformed into an intermediary independent set $I^*$. 
    
    We first bound the number of vertices in $r$-classes of $X$ in $G$ such that $r > d$.
    Let $C^+$ be a $r$-class of $X$ where $r > d$. 
    Since $G$ is $K_{d+1, d+1}$-free, $C^+$ has size at most $d$ (otherwise, $C^+ \cup N_X(C^+)$ would induce $K_{r, d+1}$ as a subgraph in $G$).
    Let $C_{> d}$ be the union of the $r$-classes of $X$ in $G$ where $r > d$.
    Since the number of such classes is at most $2 \cdot \nu \cdot k$, the size of $C_{> d}$ is at most $2 \cdot d \cdot \nu \cdot k$. 

    So from now on, we restrict our attention to the vertices of $r$-classes in $G$ with $r \leq d$. Note that, since $d \geq 2$, all vertices of $S$ are contained in those classes. 
    The first step of the proof consists in finding an intermediary large independent $I^*$ that contains at least $d$ vertices in $S$. 
    Then, we will prove how we can transform both $\Iint$ and $\Itar$ into $I^*$.

Let $C_0, \ldots, C_\ell$ be the (non-empty) $r$-classes of $X$ in $G \setminus X$ where $0 \leq r \leq d$, and $C$ be the union of the $C_i$'s for $0 \leq i \leq \ell$. 
    By assumption on $G$, we have that $\ell+1 \leq \nu \cdot |X| \leq 2 \cdot \nu \cdot k$.
    Since $G$ has size at least $\fa(d,\nu) \cdot k$, $C$ has size at least:
    \begin{align*}
        n(G) - |X| - |C_{> d}| \ \geq& \ \fa(d,\nu) \cdot k - 2k -  2 \cdot d \cdot \nu \cdot k  \geq \ (\fa(d,\nu) - d \cdot \nu - 2) \cdot  k \\
        \geq & \  \fb(d,\nu) \cdot k  \geq \  d \cdot (\nu+ 2d) \cdot (d+1) \cdot k
    \end{align*}
Hence, $C$ contains an independent set $I_C$ of size $d \cdot (\nu +2d) \cdot k$.
    Since $S$ has size at least $\fb(d,\nu)$, it also contains an independent set $I_r$ of size $d \cdot (\nu+2d) = |I_C|/k$. See \Cref{fig:deg_class} for an illustration of the different sets defined for now.

    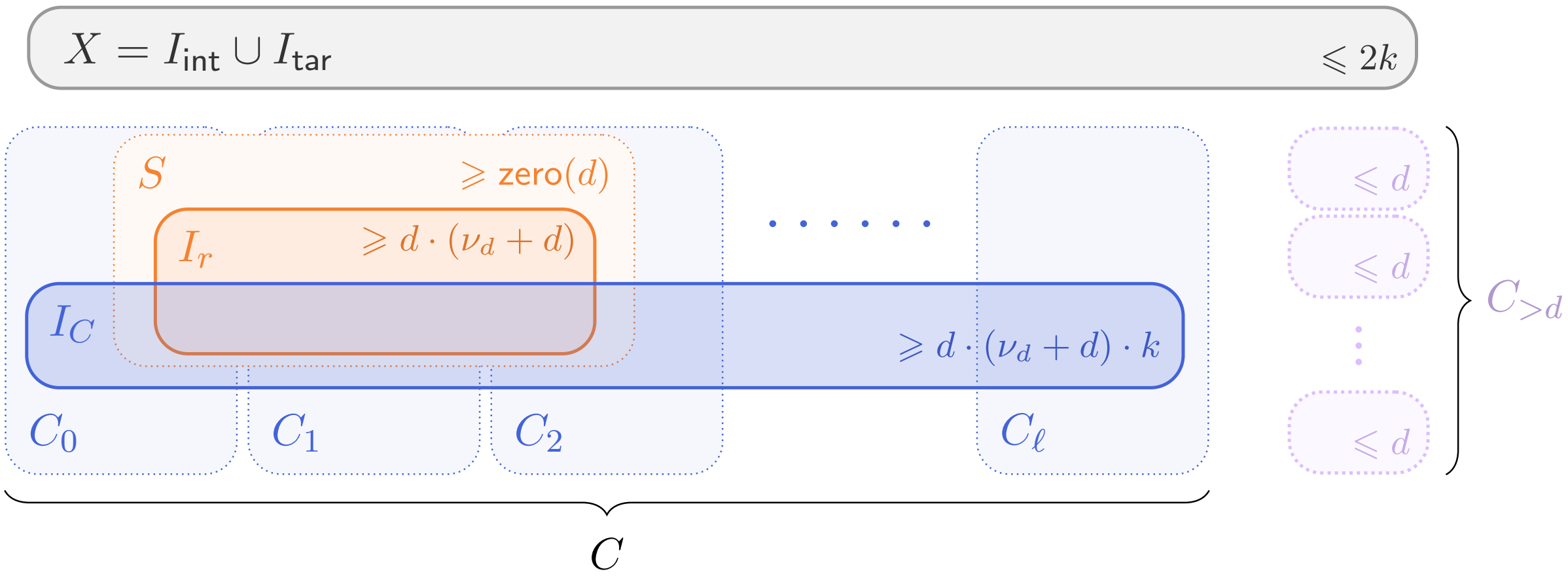
\begin{figure}[ht]
\centering
\begin{subfigure}[c]{\textwidth}
        \centering
        
        \resizebox{\linewidth}{!}{\begin{tikzpicture}[
        yscale=0.95,
            paint/.style 2 args={draw=#1, fill=#1!#2},
            bag/.style={rectangle, rounded corners=8pt,draw, thick}
        ]
            \def\W{6}
            \def\S{5}
            \def\d{4}
            
            \node[bag, draw=black!40, fill=black!5, minimum width=2*\W cm, minimum height=.7cm] (special_bag) at (0.3, -0.2) {};
            
            \node[anchor=west, text=black!80, font=\normalfont] at ([xshift=5pt, yshift=-1pt]special_bag.west) {$X = \Iint \cup \Itar$};

             \node[anchor=south east, text=black!80, font=\footnotesize] at ([xshift=-1pt, yshift=0pt]special_bag.south east) {$\leq 2k$};

            \foreach \x in {1,2,3,\S}{
                \node[bag, line width=.4, densely dotted, paint={\colorb}{5}, minimum width=2cm, minimum height=3cm] (L\x) at ({2.1*\x-(\W+1)}, -2.5) {};
            }

            \node[bag,  line width=.4, densely dotted, paint={\colord}{5}, minimum width=4.5cm, minimum height=2cm, anchor= north west] (LS) at ([xshift=-2pt, yshift=-2pt]L1.north) {};

            \node[font=\LARGE, text=\colorb] (dots) at ({2.1*4-(\W+1)}, -1.8) {$\ldots\ldots$};

            \node[bag, paint={\colord}{15}, minimum width=3.8cm, minimum height=1.25cm, anchor=south west] 
                (L1_sub) at ([xshift=10pt, yshift=3pt]LS.south west) {};
            
            \node[bag, paint={\colorb}{100}, minimum width=10cm, minimum height=.9cm, fill opacity=.2, anchor=south west] 
                (LC_sub) at ([xshift=5pt, yshift=-12pt]L1.200) {};

            \node[anchor=north west, text=\colord, font=\normalfont] at ([xshift=2pt, yshift=-2pt]LS.north west) {$S$};
            
            \node[anchor=south west, text=\colorb, font=\normalfont] at ([xshift=2pt, yshift=2pt]L1.south west) {$C_0$};
            \node[anchor=north west, text=\colord, font=\normalfont] at ([xshift=2pt, yshift=-2pt]L1_sub.north west) {$I_r$};
            \node[anchor=north west, text=\colorb, font=\normalfont] at ([xshift=2pt, yshift=-2pt]LC_sub.north west) {$I_C$};
            \node[anchor=north east, text=\colord, font=\footnotesize] at ([xshift=-2pt, yshift=-2pt]LS.north east) {$\geq \fb(d)$};
            \node[anchor=south west, text=\colorb, font=\normalfont] at ([xshift=2pt, yshift=2pt]L2.south west) {$C_1$};
            \node[anchor=south west, text=\colorb, font=\normalfont] at ([xshift=2pt, yshift=2pt]L3.south west) {$C_2$};
            \node[anchor=south west, text=\colorb, font=\normalfont] at ([xshift=2pt, yshift=2pt]L5.south west) {$C_\ell$};

            \node[anchor=south east, text=\colorb!90!black, font=\footnotesize] at ([xshift=-2pt, yshift=2pt]LC_sub.south east) {$\geq d \cdot (\nu_d +d) \cdot k$};
             \node[anchor=north east, text=\colord!90!black, font=\footnotesize] at ([xshift=-1pt, yshift=0pt]L1_sub.north east) {$\geq d \cdot (\nu_d +d)$};

            \foreach \x in {1,2,\d}{
                \node[bag, paint={\colorg}{10}, densely dotted, minimum width=1.2cm, minimum height=.7cm, text=\colorg] (R\x) at (\W-.2, -.8*\x-.5) {};
                \node[anchor=south east, text=\colorg!90!black, font=\footnotesize] at ([xshift=-1pt, yshift=0pt]R\x.south east) {$\leq d$};
            }
             \node[font=\huge, text=\colorg] (dots) at (\W-.2, -.8*3-.4) {$\vdots$};

            \draw[decorate, decoration={brace, amplitude=6pt, mirror}] 
                ([yshift=-4pt]L1.south west) -- ([yshift=-4pt]L5.south east) 
                node[midway, below=8pt, font=\normalfont] {$C$};
            
            \draw[decorate, decoration={brace, amplitude=6pt, mirror}] 
                 ([xshift=4pt]R4.south east) -- ([xshift=4pt]R1.north east)
                node[midway, right=6pt, font=\normalfont, text=\colorg!80!black] {$C_{>d}$};

        \end{tikzpicture}} 
    \end{subfigure}
    \caption{The different sets defined in \Cref{lem:yesinstance} with bounds on their sizes. Note that $S$ is in the union of at most four classes of $X$.}
    \label{fig:deg_class}
\end{figure}
 
    \begin{claim}
        The set $I_r \cup I_C$ contains an independent set $I^*$ of size at least $d \cdot \nu \cdot k$ that contains at least $d$ vertices of $I_r$.
    \end{claim}
    \begin{claimproof}
Assume by contradiction that no such independent set exists in $I_r \cup I_C$.
    Let $J$ be a subset of $I_r$ of size $d$. 
    We have that $J \cup (I_C \setminus N(J))$ is an independent set of $I_r \cup I_C$ that contains at least $d$ vertices of $I_r$.
    By assumption, we thus have that $|I_C \setminus N(J) | < d \cdot \nu \cdot  k$.
    So $N(J) \cap I_C$ has size at least $2d^2 \cdot k$. 
    In particular, summing over all subsets of $I_r$ of size $d$, it gives that the total number of edges between $I_r$ and $I_C$ is at least: \
    \begin{align*}
        \frac{\underset{J \subseteq I_r, |J| = d}{\sum}|N(J) \cap I_C|}{\binom{|I_r| -1}{d-1}}
        \geq& \ \frac{\binom{|I_r|}{d} \cdot 2d^2 \cdot k}{\frac{d}{|I_r|} \cdot \binom{|I_r|}{d}} \  = \ 2d \cdot k \cdot |I_r| = 2d \cdot |I_C| \geq d \cdot |I_C \cup I_r|.
    \end{align*}

  (the denominator representing the number of times each edge is selected, that is the number of sets containing its endpoint in $I_r$).
  This contradicts that $G$ is $d$-degenerate, which concludes the proof. 
    \end{claimproof}
    In the rest of the proof, we will prove that both $\Iint$ and $\Itar$ can be transformed into $I^*$. 
    By symmetry, it is enough to show that $\Iint$ can be transformed into $I^*$.
    We first provide an intuition for this proof.
    
Since $d$ vertices of $I^*$ are included in $I_r \subseteq S$, we can project the possible unique vertex of $\Iint$ adjacent to $S$ if it exists. Since $I^*$ is large, there is a class $D$ of $\Iint$ in $C$ that contains at least $d$ vertices of $I^*$. We will then move the tokens of $N(D) \cap \Iint$ onto $I_r \cap I^*$ to "free" the class $D$, which is possible since $D$ is in $C$ so is a $r$-class where $r \leq d$. That being done, we can now project elements on $D \cap I^*$. Since $D \cap I^*$ contains at least $d$ vertices, we will repeat this operation until $\Iint$ is completely projected into $I^*$.
    Let us now formalize the argument to project token of $\Iint$ onto $I^*$. 
    
    Let $X_0$ be the neighborhood of $S$ in $\Iint$ (containing at most one vertex by assumption), $D^*$ the union of classes of $\Iint$ in $C$ with neighborhoods $X_0$ and $\emptyset$ (hence possibly just the $0$-class if $X_0$ is empty), and let be the $D_1, \dots, D_{\ell'}$ be the other (non-empty) classes of $\Iint$ in $C$ where $\ell' < \nu \cdot k$ (the inequality being strict since $D^*$ contains at least one non-empty class of $\Iint$ in $C$). 
    Since we do not consider the neighborhood in $\Itar$, note that the $D_i$'s are not necessarily the $C_i$'s. However, the $D_i$'s are unions of $C_j$'s.
We sort the $D_i$'s by decreasing size of their intersection with $I^*$ for $1 \leq i$.
    For $1\leq i \leq \ell'$, we define $X_i$ as the neighborhood of $D_i$ in $\Iint$, and $J_i := I^* \cap ( \bigcup_{j = 1}^{i-1} D_j \cup D^*) $.
    From the ordering of the $D_i$'s, we have that, for every $1\leq i \leq \ell'$, $J_i$ contains at least $\frac{i}{\ell'} \cdot |I^*| \geq i \cdot d$ vertices (this is also true for $i =1$, since $I^* \cap I_r \subseteq I^* \cap D^*$ has size at least $d$).
    Also, note that every set $X_i$ has size at most $d$.

    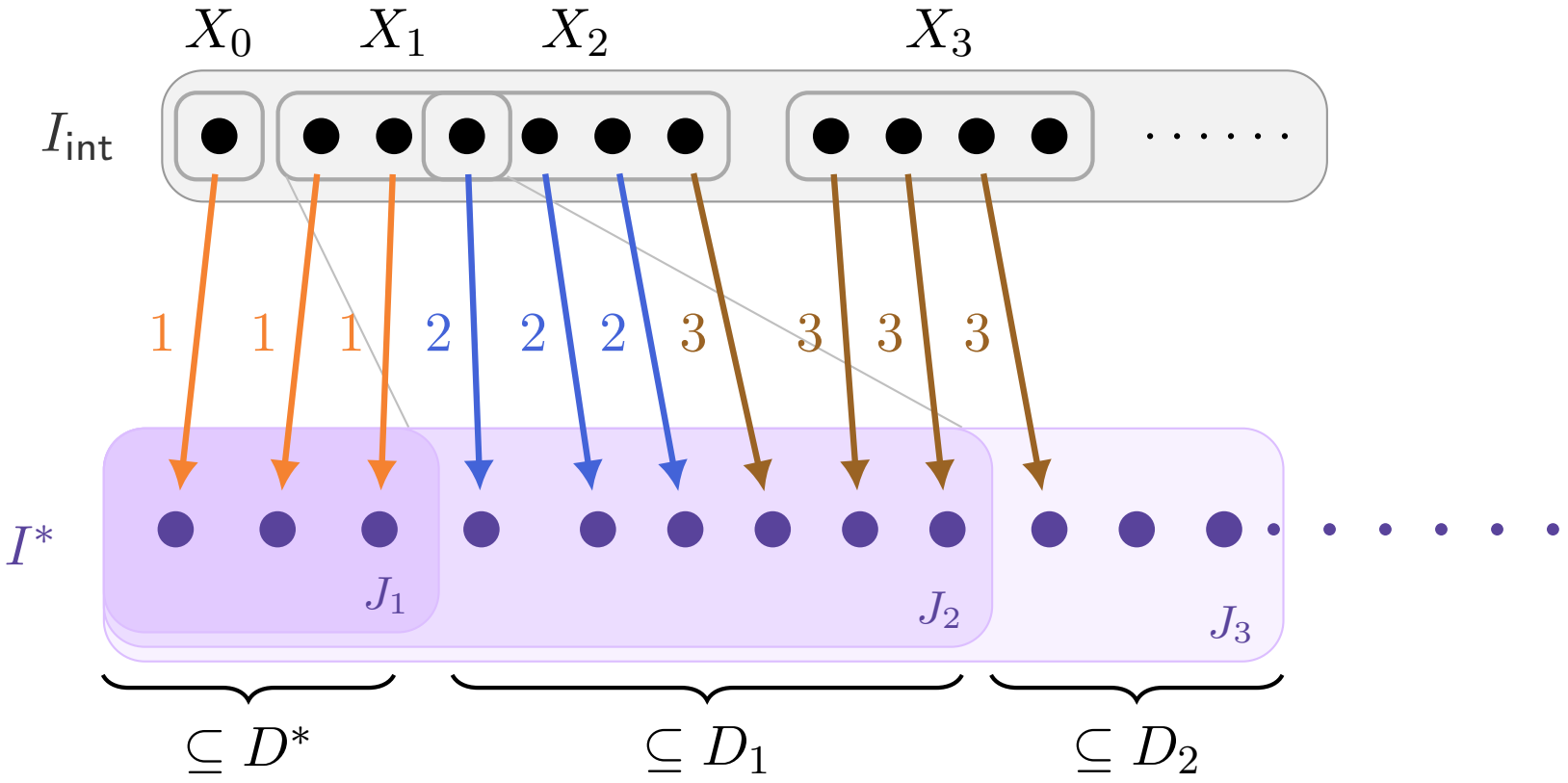
\begin{figure}[ht]
\centering
    
    \begin{subfigure}[c]{\textwidth}
        \centering
        \begin{tikzpicture}[
            paint/.style 2 args={draw=#1!#2, fill=#1!#2},
            bag/.style={rectangle, rounded corners=8pt,draw},
            fleche/.append style={line width=1.2, arrows = {-Latex[width=6pt, length=6pt]}}
        ]
        \def\W{6}

            \node[bag, draw=black!40, fill=black!5, minimum width=8cm, minimum height=.9cm, anchor=west] (special_bag) at (-5.6, 0.5) {};
            
            \node[anchor=east, text=black!80, font=\normalfont] at ([xshift=-5pt]special_bag.west) {$\Iint$};

            \node[v1] (vs) at (-5.2, -0.5 |- special_bag) {};
            \node[v1] (v1a) at (-3.5, -0.5 |- special_bag) {};
            \node[v1] (v1b) at (-4, -0.5 |- special_bag) {};
            \node[v1] (v1c) at (-4.5, -0.5 |- special_bag) {};

            \node[v1] (v2a) at (-3, -0.5 |- special_bag) {};
            \node[v1] (v2b) at (-2.5, -0.5 |- special_bag) {};
            \node[v1] (v2c) at (-2, -0.5 |- special_bag) {};

            \node[v1] (shared) at (-1, -0.5 |- special_bag) {};

            \node[v1] (v3a) at (0.5, -0.5 |- special_bag) {};
            \node[v1] (v3b) at (0, -0.5 |- special_bag) {};
            \node[v1] (v3c) at (-.5, -0.5 |- special_bag) {};

            \node[anchor= west, font=\large] (isdots) at (1, -0.5 |- special_bag) {$\ldots\ldots$};

            \node[draw=\colora, thick, rounded corners=4pt, fit=(vs), inner sep=5pt] (sbs) {};
            \node[draw=\colora, thick, rounded corners=4pt, fit=(v1a) (v1b) (v1c), inner sep=5pt] (sb1) {};
            \node[draw=\colora, thick, rounded corners=4pt, fit=(v1a) (v2a) (v2b) (v2c), inner sep=5pt] (sb2) {};
            \node[draw=\colora, thick, rounded corners=4pt, fit=(shared) (v3a) (v3b) (v3c), inner sep=5pt] (sb3) {};

            \node[anchor=south, font=\normalfont] at ([yshift=3pt]sbs.north) {$X_0$};
            \node[anchor=south, font=\normalfont] at ([yshift=3pt]sb1.north) {$X_1$};
            \node[anchor=south, font=\normalfont] at ([yshift=3pt]sb2.north) {$X_2$};
            \node[anchor=south, font=\normalfont] at ([yshift=3pt]sb3.north) {$X_3$};

            \draw[\colora!75] ([xshift=2pt, yshift=1pt]sb1.south west) -- (-3.9, -1.5);
            \draw[\colora!75] ([xshift=-1pt, yshift=1pt]sb1.south east) -- (-0.1, -1.5);

            \node[bag, paint={\colorg}{100}, minimum width=8.1cm, minimum height=1.6cm, fill opacity=.2, anchor=north west] 
                (J3) at (-\W, -1.5) {};
                
            \node[bag, paint={\colorg}{100}, minimum width=6.1cm, minimum height=1.5cm, fill opacity=.4, anchor=north west] 
                (J2) at (-\W, -1.5) {};

            \node[bag, paint={\colorg}{100}, minimum width=2.3cm, minimum height=1.4cm, fill opacity=.6, anchor=north west] 
                (J1) at (-\W, -1.5) {};

            \node[anchor=south east, text=\colori, font=\footnotesize] at ([xshift=-2pt, yshift=0pt]J1.south east) {$J_1$};
            \node[anchor=south east, text=\colori, font=\footnotesize] at ([xshift=-2pt, yshift=0pt]J2.south east) {$J_2$};
            \node[anchor=south east, text=\colori, font=\footnotesize] at ([xshift=-2pt, yshift=0pt]J3.south east) {$J_3$};

            \node[anchor=east, text=\colori, font=\normalfont] at ([xshift=-5pt]J3.west) {$I^*$};

            \node[font=\Huge, text=\colori] (dots) at ({-\W + 9}, -2.2) {$\ldots\ldots$};

            \draw[decorate, decoration={brace, amplitude=5pt, mirror}, thick] 
                (-\W, -3.2) -- ++(2, 0) node[midway, below=6pt, font=\normalfont] {$\subseteq D^*$};
                
            \draw[decorate, decoration={brace, amplitude=5pt, mirror}, thick] 
                ({-\W + 2.4}, -3.2) -- ++(3.5, 0) node[midway, below=6pt, font=\normalfont] {$\subseteq D_1$};

            \draw[decorate, decoration={brace, amplitude=5pt, mirror}, thick] 
                ({-\W + 6.1}, -3.2) -- ++(2, 0) node[midway, below=6pt, font=\normalfont] {$\subseteq D_2$};

            \foreach \x in {10,...,12}{
            \node[v1, \colori] (u\x) at ({-\W + .5 + \x*.6}, -2.2) {};
            }

            \foreach \x in {1,...,4}{
            \node[v1, \colori] (u\x) at ({-\W -.2 + \x*.7}, -2.2) {};
            }

            \foreach \x in {5,...,9}{
            \node[v1, \colori] (u\x) at ({-\W + .4 + \x*.6}, -2.2) {};
            }

            \begin{scope}[shorten <=4pt, shorten >=4pt]
                \draw[fleche, \colord] (vs) -- (u1) node[midway, \colord, left] {$1$};
                \draw[fleche, \colord] (v1c) -- (u2) node[midway, \colord, left] {$1$};
                \draw[fleche, \colord] (v1b) -- (u3) node[midway, \colord, left] {$1$};
                \draw[fleche, \colorb] (v1a) -- (u4) node[midway, \colorb, left] {$2$};
                \draw[fleche, \colorb] (v2a) -- (u5) node[midway, \colorb, left] {$2$};
                \draw[fleche, \colorb] (v2b) -- (u6) node[midway, \colorb, left] {$2$};
                \draw[fleche, \colorc] (v2c) -- (u7) node[midway, \colorc, left] {$3$};
                \draw[fleche, \colorc] (shared) -- (u8) node[midway, \colorc, left] {$3$};
                \draw[fleche, \colorc] (v3c) -- (u9) node[midway, \colorc, left] {$3$};
                \draw[fleche, \colorc] (v3b) -- (u10) node[midway, \colorc, left] {$3$};
\end{scope}

        \end{tikzpicture}\end{subfigure}
    \caption{The beginning of the transformation from $\Iint$ (in black) to $I^*$ (in \colnamei). First, we move the possible token on $X_0$ onto $J_1$, followed by all but one token on $X_1$ onto $J_1$, then the remaining token of $X_1$ with all but one token of $X_2$ to $J_2$, etc. }
    \label{fig:pump_lemma}
\end{figure}

    We now prove by induction that we can move all but one token on $\bigcup_{j= 0}^{i}X_j$ onto $J_i$ for every $i\geq 1$. The transformation will follow the scheme illustrated in \Cref{fig:pump_lemma}.
    For $i=1$, we can project first the possible unique token of $X_0$, then all but one token on $X_1$ (so at most $d$ tokens in total) onto $J_1 = D^* \cap I^*$ since $J_1$ has size at least $d$ and is not adjacent to vertices of $X_1$.
    Now, suppose that, for $2\leq i < s$, we have moved all but one tokens on $\bigcup_{j= 1}^{i-1}X_j$ onto $J_{i-1}$. 
    We prove that we can now move all but one token on $X_i \setminus (\bigcup_{j<i}X_j))$ onto $J_i$. 
    Since the $X_j$'s have size at most $d$, we have moved at most $(i-1)\cdot d$ token onto $J_{i-1}$.
    Since $J_i$ has size at least $i \cdot d$ and is independent, we can first move the  remaining token of  $X_i \setminus (\bigcup_{j<i}X_j))$ then move every token of $X_i \setminus (\bigcup_{j<i}X_j))$ onto $J_i$, which concludes the induction.
    
    In particular, we can project all but one token on $\bigcup_{j= 1}^{s}X_j$ onto $J_s \subseteq I^*$. 
    The vertices of $\Iint \setminus ( \bigcup_{j= 1}^{i}X_i)$ have in fact no neighbors in $C \setminus X$, thus no neighbors in $I^*$. 
    Thus, we can move the remaining token of $\bigcup_{j= 1}^{s}X_j$ onto $I^*$, then move every token on $\Iint \setminus (\bigcup_{j= 1}^{i}X_i)$ onto $I^*$.

    Hence, we can transform $\Iint$ into a subset of $I^*$. By symmetry, we can also transform $\Itar$ into a subset of $I^*$. Since a transformation between two subsets of a same independent set always exists, it concludes the proof.
\end{proof}

\section{Proof scheme for bounded widths}

We now provide our kernelization algorithms for graphs of bounded widths. We first give an informal outline of the proofs, then provide additional definitions in Subsection~\ref{subsec:defs}. Then we prove the linear kernel for bounded pathwidth graphs in \Cref{sec:pw}, and defer the proof on bounded treewidth graphs to \Cref{sec:tw}.

\subsection{Layout of the proofs}
In both proofs, we will quickly reduce ourselves to the case where the input $(G,\Iint,\Itar)$ is a large yes-instance where we only need to find one irrelevant vertex which can be removed.

Then, the two proofs builds a partition of the vertices with respect to a particular set, called \emph{special vertices}, introduced first in Ito et al.~\cite{IKO}.
The difference is that we will inductively update the set of special vertices $X$, as it was first proposed in~\cite{BousquetMP17}.
And, at each step of the algorithm, we will either find an irrelevant vertex or add vertices to $X$.
The method to update the special vertices differs between our two algorithms, but the special vertices share some common properties: 
(i)  $\Iint \cup \Itar$ is always included in $X$,
(ii) the size of $X$ stays linear with respect to the parameter $k$, and
(iii) the irrelevant vertex we find is not special.

To find an irrelevant vertex among the \emph{ordinary vertices} (that is, vertices that are not special), the two algorithms will also rely on a same notion: \emph{$X$-slices}, which we define formally in the next section. 
Informally, $X$-slices forms a partition of subtrees of our tree-decomposition (or subpaths of our path-decomposition) where each slice only interacts with a small subset of special vertices.
However, the way we use these slices differs between the two algorithms:
\begin{itemize}
    \item 
On path-decompositions, we update the set of special vertices by adding small covers of each slice. In particular, we add at least one vertex of each bag that is not already full of special vertices, hence we update at most $p+1$ times (where $p+1$ is the pathwidth of our graph). If we do not find such a small cover in some slice, then this slice admits a large cover. In such a case, we manage to prove that there is an irrelevant vertex inside.
    \item 
On tree-decompositions, the notion of cover does not translate well, we will use instead the neighborhood classes of $X$ in each slice. 
With again a definition of ``small'' and ``large'' that we again do not explicit now, we distinguish two cases: either a slice has only large classes or all slices have at least one small class. 
In the former case, we directly conclude and in the latter case, we update the set of special vertices by adding small classes of $X$. 
Here, the fact that we can update the set $X$ only a bounded number of times is not true anymore. However, if we update a certain number of times, we prove that all ordinary vertices that are in big classes at this point are irrelevant.
\end{itemize}

\subsection{Additional definitions}
\label{subsec:defs}

Although some of the notions below can be naturally extended to tree-decompositions, we defer their general definitions to the appendix, and only introduce them on path-decompositions here. 

\paragraph{Nodes and vertices.}
To avoid confusion, we emphasize that the term \emph{node} is always used to refer to an element of $V(\cP)$, while \emph{vertex} is always used to refer to an element of $V(G)$.
For a subset $\A$ of nodes, we denote by $B(\A):= \bigcup_{a \in \A} B_a$ the set of \emph{vertices associated with $\A$}. 
Likewise, for a subgraph $\cQ$ of $\cP$, we denote by  $B(\cQ):= \bigcup_{a \in V(\cQ)} B_a$ the set of \emph{vertices associated with $\cQ$}.

\paragraph{Ordered path-decompositions.}
A path-decomposition $(\cP, \B)$ is said to be \emph{ordered from $a$} if $a$ is an extremity of $\cP$, and the node of $\cP$ are ordered from $a$. In this case, $a$ is called the \emph{root} of the path-decomposition. Moreover, we call the \emph{root} of an ordered path its first node.
Let $\cP$ be an ordered path-decomposition. 
For every vertex $v$ of $G$, the \emph{root of $v$ in $\cP$}, denoted by $R_v$, is the first vertex of $\cP_v$ in $\cP$.
For a node $a$ of $\cP$, let us denote by $\cP_a$ the subpath of $\cP$ starting at $a$. 
Hence, for a vertex $v$ of $G$, we have that $\cP_v \subseteq \cP_{R_v}$.

\paragraph{Slices.}
Suppose that we are given a subset $X$ of \emph{special vertices} of $G$.
We define an \emph{ordinary vertex} as a vertex that is not in $X$.
Let $(\B, \cP)$ be an ordered path-decomposition of $G$ such that the bag of the root of $\cP$ contains a special vertex.

An \emph{$X$-slice $\S$} of $\cP$ is an ordered subpath of $\cP$ starting at the root of a vertex in $X$ and finishing at a node just before the first other root of a vertex in $X$.
Equivalently, if we denote by $R_X$ the union of the nodes $R_x$ for $x \in X$, an $X$-slice of $\cP$ is the connected component of $R_x$ in $\cP_{R_x} \setminus (R_X \setminus \{ R_x \})$ for some $x \in X$.
 See \Cref{fig:slice_def} for an illustration.
 We denote by $Sl(X)$ the set of $X$-slices of $\cP$.
Note that if several vertices of $X$ have the same root, then they all define the same slice $\S$. Note moreover that all the nodes that belong to the same slice $\S$ do not necessarily contain the same subset of $X$ in their bag.
However, every vertex of $X$ associated with $\S$ is contained in the bag of the root of $\S$. 
Finally, note that, since the roots of different slices correspond also to roots $R_x$ for some $x$ in $X$, the number of slices is at most $|X|$, i.e. $|Sl(X)| \leq |X|$.

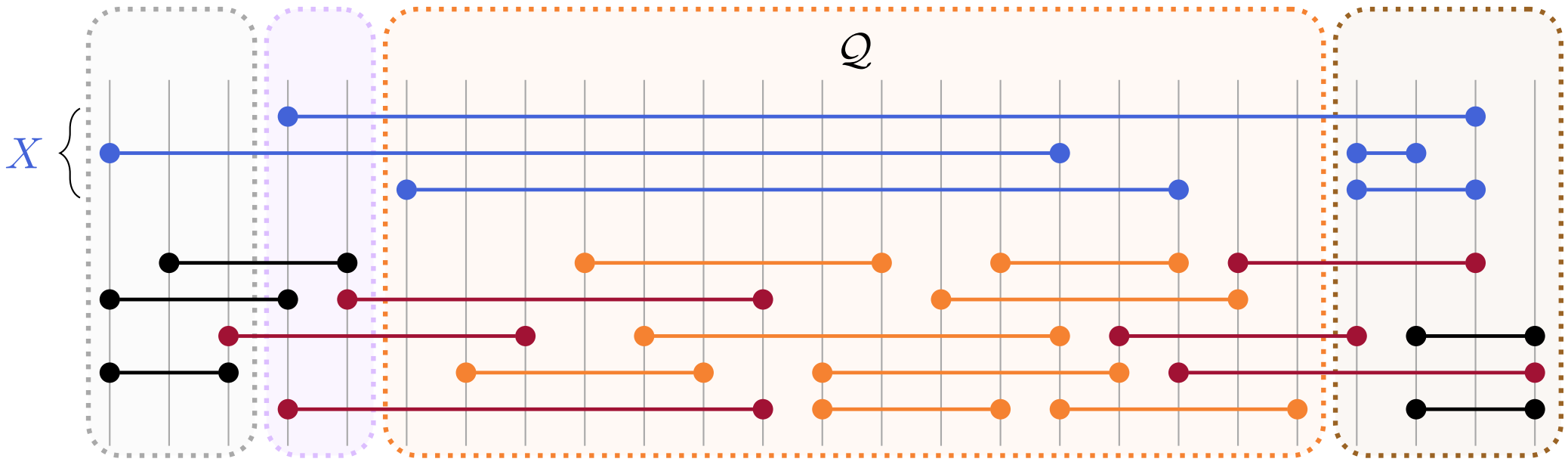
\begin{figure}[ht] 
    \centering
 \begin{tikzpicture}[ecol/.append style={line width=.9}, vcol/.append style={scale=0.7}, 
            bag/.style={rectangle, rounded corners=8pt,draw, very thick}]

    \def\L{0.52} 
    \def\W{0.32}

  \node[bag, anchor=north west, dotted, draw=\colora, fill=\colora!5, minimum width=2.8*\L cm, minimum height=12.2*\W cm] (slice1) at ([xshift=-.4*\L cm, yshift=0cm]1*\L,12*\W) {};

  \node[bag, anchor=north west, dotted, draw=\colorg, fill=\colorg!15, minimum width=1.8*\L  cm, minimum height=12.2*\W cm] (slice2) at ([xshift=-.4*\L cm, yshift=0cm]4*\L,12*\W) {};

  \node[bag, anchor=north west, dotted, draw=\colorc, fill=\colorc!5, minimum width=3.8*\L  cm, minimum height=12.2*\W cm] (slice3) at ([xshift=-.4*\L cm, yshift=0cm]22*\L,12*\W) {};
  
  \node[bag, anchor=north west, dotted, draw=\colord, fill=\colord!5, minimum width=15.8*\L  cm, minimum height=12.2*\W cm] (slice4) at ([xshift=-.4*\L cm, yshift=0cm]6*\L,12*\W) {};
  
    \def\N{25}
    \foreach \x in {1,...,5,22,23,24,25}{
        \draw[\colora, thin] (\L*\x, 10*\W) -- (\L*\x, 0);
    }

    \foreach \x in {6,...,21}{
        \draw[\colora, thin] (\L*\x, 10*\W) -- (\L*\x, 0);
    }

    \node[vcol=3/] (s1L) at (1*\L, 8*\W) {};
    \node[vcol=3/] (s1R) at (17*\L, 8*\W) {};
    \draw[ecol=3] (s1L) -- (s1R);

    \node[vcol=3/] (s2L) at (6*\L, 7*\W) {};
    \node[vcol=3/] (s2R) at (19*\L, 7*\W) {};
    \draw[ecol=3] (s2L) -- (s2R);

    \node[vcol=3/] (s3L) at (22*\L, 8*\W) {};
    \node[vcol=3/] (s3R) at (23*\L, 8*\W) {};
    \draw[ecol=3] (s3L) -- (s3R);
    
    \node[vcol=3/] (s5L) at (22*\L, 7*\W) {};
    \node[vcol=3/] (s5R) at (24*\L, 7*\W) {};
    \draw[ecol=3] (s5L) -- (s5R);

    \node[vcol=3/] (s4L) at (4*\L, 9*\W) {};
    \node[vcol=3/] (s4R) at (24*\L, 9*\W) {};
    \draw[ecol=3] (s4L) -- (s4R);

    \node[vcol=0/] (o1aL) at (2*\L, 5*\W) {}; \node[vcol=0/] (o1aR) at (5*\L, 5*\W) {}; \draw[ecol=0] (o1aL) -- (o1aR);
    \node[vcol=2/] (o1bL) at (9*\L, 5*\W) {}; \node[vcol=2/] (o1bR) at (14*\L, 5*\W) {}; \draw[ecol=2] (o1bL) -- (o1bR);
    \node[vcol=2/] (o1cL) at (16*\L, 5*\W) {}; \node[vcol=2/] (o1cR) at (19*\L, 5*\W) {}; \draw[ecol=2] (o1cL) -- (o1cR);
    \node[vcol=5/] (o1dL) at (20*\L, 5*\W) {}; \node[vcol=5/] (o1dR) at (24*\L, 5*\W) {}; \draw[ecol=5] (o1dL) -- (o1dR);

    \node[vcol=0/] (o2aL) at (1*\L, 4*\W) {}; \node[vcol=0/] (o2aR) at (4*\L, 4*\W) {}; \draw[ecol=0] (o2aL) -- (o2aR);
    \node[vcol=5/] (o2bL) at (5*\L, 4*\W) {}; \node[vcol=5/] (o2bR) at (12*\L, 4*\W) {}; \draw[ecol=5] (o2bL) -- (o2bR);
    \node[vcol=2/] (o2cL) at (15*\L, 4*\W) {}; \node[vcol=2/] (o2cR) at (20*\L, 4*\W) {}; \draw[ecol=2] (o2cL) -- (o2cR);

    \node[vcol=5/] (o3aL) at (3*\L, 3*\W) {}; \node[vcol=5/] (o3aR) at (8*\L, 3*\W) {}; \draw[ecol=5] (o3aL) -- (o3aR);
    \node[vcol=2/] (o3bL) at (10*\L, 3*\W) {}; \node[vcol=2/] (o3bR) at (17*\L, 3*\W) {}; \draw[ecol=2] (o3bL) -- (o3bR);
    \node[vcol=5/] (o3cL) at (18*\L, 3*\W) {}; \node[vcol=5/] (o3cR) at (22*\L, 3*\W) {}; \draw[ecol=5] (o3cL) -- (o3cR);
    \node[vcol=0/] (o3dL) at (23*\L, 3*\W) {}; \node[vcol=0/] (o3dR) at (25*\L, 3*\W) {}; \draw[ecol=0] (o3dL) -- (o3dR);

    \node[vcol=0/] (o4aL) at (1*\L, 2*\W) {}; \node[vcol=0/] (o4aR) at (3*\L, 2*\W) {}; \draw[ecol=0] (o4aL) -- (o4aR);
    \node[vcol=2/] (o4bL) at (7*\L, 2*\W) {}; \node[vcol=2/] (o4bR) at (11*\L, 2*\W) {}; \draw[ecol=2] (o4bL) -- (o4bR);
    \node[vcol=2/] (o4cL) at (13*\L, 2*\W) {}; \node[vcol=2/] (o4cR) at (18*\L, 2*\W) {}; \draw[ecol=2] (o4cL) -- (o4cR);
    \node[vcol=5/] (o4dL) at (19*\L, 2*\W) {}; \node[vcol=5/] (o4dR) at (25*\L, 2*\W) {}; \draw[ecol=5] (o4dL) -- (o4dR);

    \node[vcol=5/] (o5aL) at (4*\L, 1*\W) {}; \node[vcol=5/] (o5aR) at (12*\L, 1*\W) {}; \draw[ecol=5] (o5aL) -- (o5aR);
    \node[vcol=2/] (o5bL) at (13*\L, 1*\W) {}; \node[vcol=2/] (o5bR) at (16*\L, 1*\W) {}; \draw[ecol=2] (o5bL) -- (o5bR) ;
    \node[vcol=2/] (o5cL) at (17*\L, 1*\W) {}; \node[vcol=2/] (o5cR) at (21*\L, 1*\W) {}; \draw[ecol=2] (o5cL) -- (o5cR) ;
    \node[vcol=0/] (o5cL) at (23*\L, 1*\W) {}; \node[vcol=0/] (o5cR) at (25*\L, 1*\W) {}; \draw[ecol=0] (o5cL) -- (o5cR) ;

    \node[font=\normalfont, anchor=north] (Q) at ([yshift=-.1cm]slice4.north) {$\cQ$};
    \draw[decorate, decoration={brace, amplitude=5pt, mirror}] 
                 ([xshift=0pt, yshift=2pt]0.5*\L,9*\W) -- ([xshift=0pt, yshift=-2pt]0.5*\L,7*\W)
                node[midway, left=5pt, font=\normalfont, text=\colorb] {$X$};

\end{tikzpicture}
  \caption{A path decomposition ordered from its left extremity, where vertical lines represent nodes and horizontal intervals represent $\cP_v$ for each vertex $v$ of the graph. The special vertices are in \colnameb{} and dotted rectangles represent $X$-slices. The private vertices of $\cQ$ are in \colnamed, its border vertices in \colnamee, while the ordinary vertices not associated with $\cQ$ are in black.}  
        \label{fig:slice_def_pw}
\end{figure} 
Let $\S \in Sl(X)$. 
We denote by $X(\S)$ the set of special vertices associated with $\S$, that is, vertices $x$ of $X$ such that $\cP_x$ intersects $\S$. Note that $X(\S)$ is included in the bag of the root of $\S$.
We denote by $U[\S]$ the set of ordinary vertices of $G$ associated with $\S$. Equivalently, $U[\S]$ is the set of vertices $v$ in $V(G) \setminus X$ such that $\cP_v$ intersects $\S$.
A \emph{private vertex} of $\S$ is a vertex $v$ in $U[\S]$ such that $\cP_v$ is included in $\S$. 
We denote by $\Ui(\S)$ the set of private vertices of $\S$. 
A \emph{border vertex} of $\S$ is a vertex in $U[\S]$ that is not private, i.e. a vertex $v$ such that $\cP_v$ intersects $\S$ but is not included in $\S$. 
We denote by $\partial U(\S) := U[\S] \setminus \Ui(\S)$ the set of border vertices of $\S$.
Note that we hence have that:
\begin{align*}
    B(\S) = X(\S) \sqcup U[\S] = X(\S) \sqcup \Ui(\S) \sqcup \partial U(\S),
\end{align*}
where $\sqcup$ denotes a disjoint union.
Also note that, for any $X$-slice $\S$, the neighborhood of private vertices of $\S$ is included in $U[\S] \cup X(\S)$, and a border vertex of $\S$ belongs to the bag of a root $R_x$, for some $x$ in $X$.
Finally observe that, for every $X$-slice $\S$ of $\cP$, the number of border vertices of $\S$ is at most $2p$ where $p$ is the width of $\cP$.

\begin{figure}[ht]
    \centering
 \begin{tikzpicture}[ecol/.append style={line width=.9}, vcol/.append style={scale=0.7}]

    \def\L{0.5} 
    \def\W{0.32} 
    
    \def\N{25}
    \foreach \x in {1,...,5,22,23,24,25}{
        \draw[\colora!50, dashed, thin] (\L*\x, 10*\W) -- (\L*\x, 0);
    }

    \foreach \x in {6,...,21}{
        \draw[\colora, thin] (\L*\x, 10*\W) -- (\L*\x, 0);
    }

    \node[vcol=3/] (s1L) at (1*\L, 8*\W) {};
    \node[vcol=3/] (s1R) at (17*\L, 8*\W) {};
    \draw[ecol=3] (s1L) -- (s1R);

    \node[vcol=3/] (s2L) at (6*\L, 7*\W) {};
    \node[vcol=3/] (s2R) at (19*\L, 7*\W) {};
    \draw[ecol=3] (s2L) -- (s2R);

    \node[vcol=3/] (s3L) at (22*\L, 8*\W) {};
    \node[vcol=3/] (s3R) at (25*\L, 8*\W) {};
    \draw[ecol=3] (s3L) -- (s3R);

    \node[vcol=3/] (s4L) at (4*\L, 9*\W) {};
    \node[vcol=3/] (s4R) at (24*\L, 9*\W) {};
    \draw[ecol=3] (s4L) -- (s4R);

    \node[vcol=0/] (o1aL) at (2*\L, 5*\W) {}; \node[vcol=0/] (o1aR) at (7*\L, 5*\W) {}; \draw[ecol=0] (o1aL) -- (o1aR);
    \node[vcol=0/] (o1bL) at (9*\L, 5*\W) {}; \node[vcol=0/] (o1bR) at (14*\L, 5*\W) {}; \draw[ecol=0] (o1bL) -- (o1bR);
    \node[vcol=0/] (o1cL) at (16*\L, 5*\W) {}; \node[vcol=0/] (o1cR) at (19*\L, 5*\W) {}; \draw[ecol=0] (o1cL) -- (o1cR);
    \node[vcol=1/] (o1dL) at (20*\L, 5*\W) {}; \node[vcol=1/] (o1dR) at (24*\L, 5*\W) {}; \draw[ecol=1] (o1dL) -- (o1dR) node[midway, above] {$u$};

    \node[vcol=0/] (o2aL) at (1*\L, 4*\W) {}; \node[vcol=0/] (o2aR) at (4*\L, 4*\W) {}; \draw[ecol=0] (o2aL) -- (o2aR);
    \node[vcol=2/] (o2bL) at (5*\L, 4*\W) {}; \node[vcol=2/] (o2bR) at (12*\L, 4*\W) {}; \draw[ecol=2] (o2bL) -- (o2bR);
    \node[vcol=1/] (o2cL) at (15*\L, 4*\W) {}; \node[vcol=1/] (o2cR) at (20*\L, 4*\W) {}; \draw[ecol=1] (o2cL) -- (o2cR);

    \node[vcol=0/] (o3aL) at (3*\L, 3*\W) {}; \node[vcol=0/] (o3aR) at (8*\L, 3*\W) {}; \draw[ecol=0] (o3aL) -- (o3aR);
    \node[vcol=2/] (o3bL) at (10*\L, 3*\W) {}; \node[vcol=2/] (o3bR) at (17*\L, 3*\W) {}; \draw[ecol=2] (o3bL) -- (o3bR);
    \node[vcol=2/] (o3cL) at (18*\L, 3*\W) {}; \node[vcol=2/] (o3cR) at (22*\L, 3*\W) {}; \draw[ecol=2] (o3cL) -- (o3cR);
    \node[vcol=1/] (o3dL) at (23*\L, 3*\W) {}; \node[vcol=1/] (o3dR) at (25*\L, 3*\W) {}; \draw[ecol=1] (o3dL) -- (o3dR);

    \node[vcol=0/] (o4aL) at (1*\L, 2*\W) {}; \node[vcol=0/] (o4aR) at (6*\L, 2*\W) {}; \draw[ecol=0] (o4aL) -- (o4aR);
    \node[vcol=0/] (o4bL) at (7*\L, 2*\W) {}; \node[vcol=0/] (o4bR) at (11*\L, 2*\W) {}; \draw[ecol=0] (o4bL) -- (o4bR);
    \node[vcol=0/] (o4cL) at (13*\L, 2*\W) {}; \node[vcol=0/] (o4cR) at (18*\L, 2*\W) {}; \draw[ecol=0] (o4cL) -- (o4cR);
    \node[vcol=0/] (o4dL) at (19*\L, 2*\W) {}; \node[vcol=0/] (o4dR) at (25*\L, 2*\W) {}; \draw[ecol=0] (o4dL) -- (o4dR);

    \node[vcol=0/] (o5aL) at (4*\L, 1*\W) {}; \node[vcol=0/] (o5aR) at (12*\L, 1*\W) {}; \draw[ecol=0] (o5aL) -- (o5aR) node[midway, below] {$v_L$};
    \node[vcol=0/] (o5bL) at (13*\L, 1*\W) {}; \node[vcol=0/] (o5bR) at (16*\L, 1*\W) {}; \draw[ecol=0] (o5bL) -- (o5bR) ;
    \node[vcol=0/] (o5cL) at (17*\L, 1*\W) {}; \node[vcol=0/] (o5cR) at (21*\L, 1*\W) {}; \draw[ecol=0] (o5cL) -- (o5cR) node[midway, below] {$v_R$};

   \node[ above=8pt, font=\normalfont] at ([yshift=2pt]21*\L,10*\W) {$R$};
   \node[ above=8pt, font=\normalfont] at ([yshift=2pt]6*\L,10*\W) {$L$};

    \draw[decorate, decoration={brace, amplitude=6pt, mirror}] 
                 ([yshift=5pt]21*\L,10*\W) -- ([yshift=5pt]6*\L,10*\W)
                node[midway, above=8pt, font=\normalfont] {$\cQ$};

    \draw[decorate, decoration={brace, amplitude=5pt, mirror}] 
                 ([xshift=-5pt, yshift=2pt]1*\L,9*\W) -- ([xshift=-5pt, yshift=-2pt]1*\L,7*\W)
                node[midway, left=5pt, font=\normalfont, text=\colorb] {$X$};

\end{tikzpicture}
\caption{ The $X$-slice $\cQ$ (in plain vertical lines) has an ordinary cover of size $3$ (in \colnamed), which is minimum. The vertices $v_L$ and $v_R$ are left and right anchors of $\cQ$. The wingspan of the vertex $u$ is \colnameg. }
    \label{fig:path_cover}
\end{figure}
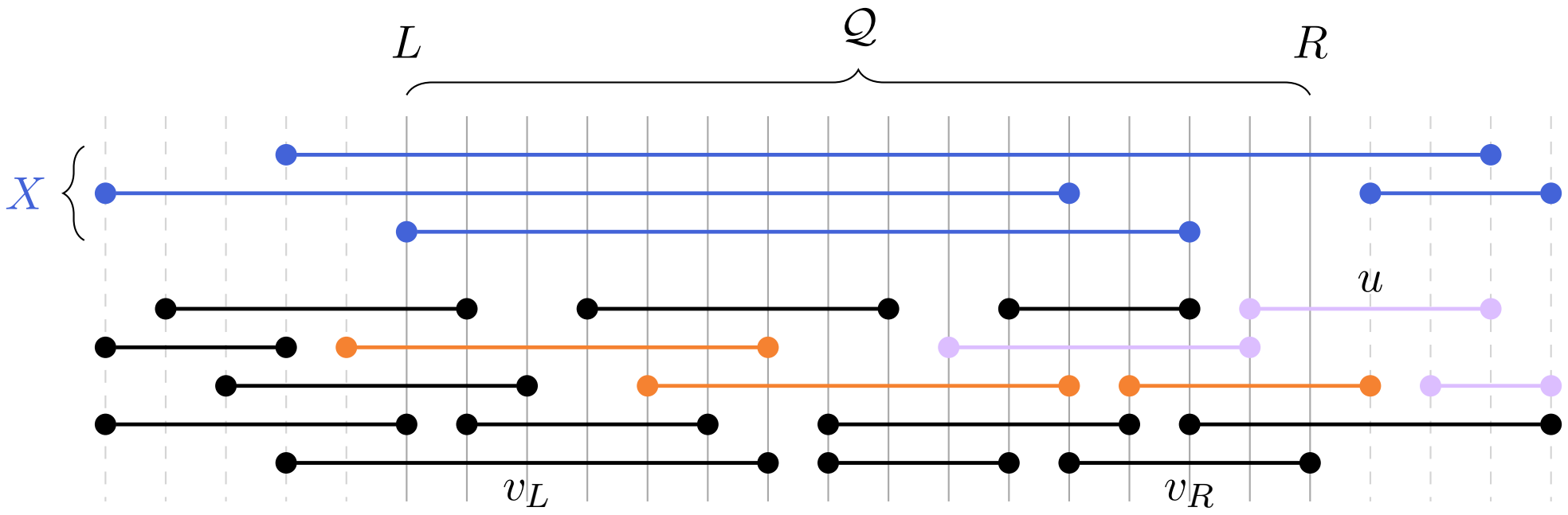

\paragraph{Covers.} Let $X$ be a special set of vertices, and $\A$ be a subset of nodes. We say that a subset $Y$ of vertices \emph{covers} $\A$ if every bag of a node in $\A$ contains at least one vertex of $Y$. 
An \emph{ordinary cover} $Y$ of $\A$ is a subset of $V(G) \setminus X$ that covers all nodes in $\A$ whose bag contains an ordinary vertex (see \Cref{fig:path_cover}).
The \emph{ordinary covering number} of $\A$, denoted by $\cn_X(\A)$, is the minimum size of an ordinary cover of $\A$.
We naturally extend all these definitions to subgraphs $\S$ of $\cP$ by applying them on the node set of $\S$.

Let $\Q$ be an $X$-slice of a ordered path-decomposition, and $L$ and $R$ be the nodes of $\Q$ at its extremities.  
We define the \emph{wingspan} of a vertex $u$ as the 3-vertex set $\{u, u', u''\}$, where $u'$ and $u''$ each share at least one bag with $u$, and are chosen such that the union of all bags containing $u$, $u'$, or $u''$ contains as many vertices as possible  (see \Cref{fig:path_cover}).
We also define the \emph{left anchor} $v_L$ and the \emph{right anchor} $v_R$ of $\Q$ as vertices of $U[\Q]$ contained in respectively $B_L$ and $B_R$ that spans a maximum number of bags of $\Q$.  
Note that the left and right anchor of $\Q$ covers the nodes of $\Q$ whose bag contains a border vertex of $\Q$.

We prove that we can find an independent set in a minimum ordinary cover by taking one vertex over two:

\begin{lemma}\label{lem:cover_pw}
    Let $X$ be a special set of vertices and $\Q$ be a $X$-slice.  
    Let $W$ be a subset of private vertices of $\Q$ and $\Q_W$ be the set of nodes of $\Q$ whose bag intersects $W$. Then, for every vertex $x$, $W\setminus\{x\}$ contains an independent set of size at least $\lfloor \cn_X(\Q_W)/2 \rfloor$.
\end{lemma}

\begin{proof}
    Let $W_0$ be a subset of vertices of $W$ which cover $\Q_W$ of minimum size.
    Hence $|W_0| \geq \cn_X(\Q_W)$.  
    By sorting the vertices of $W_0$ by order of their roots in the path-decomposition, we can take every other vertex and form two independent sets $I_1$ and $I_2$ of size $\lceil |W_0|/2 \rceil$, and $\lfloor |W_0|/2 \rfloor$ respectively.
    No matter whether $|W_0|$ is even or odd, and whether $x$ is in $W_0$ or not, $W_0 \setminus \{x \}$ always contains an independent set of size at least $\lfloor |W_0|/2 \rfloor \geq \lfloor \cn_X(\Q_W)/2 \rfloor$. 
\end{proof}

\section{Bounded pathwidth}\label{sec:pw}

In this section, we prove the following.
\begin{theorem}\label{thm:pw}
    $\TJISR$ admits a linear kernel on bounded pathwidth graphs.
\end{theorem}

We first define several constants of use in the proof: let $\fa(p, \nu_p)$ and $\fb(p, \nu_p)$ be the constants given by \Cref{lem:yesinstance} for $p$-degenerate graphs where $\nu_p$ is the maximum $1$-neighborhood complexity of graph of pathwidth at most $p$.
We set:
\begin{align*}
    \fd(p) := \frac{2p+7}{3}, & & \fc(p) :=  2^{p+1} \cdot 3^{2^{p+1}} \cdot (2^{p+1})! \cdot \fd(p) + \fb(p, \nu_p).
\end{align*}

Let $G$ be a graph and suppose we are given a path-decomposition $(\PP,\B)$ of $G$ of width at most $p$.
We arbitrarily ordered $\PP$ from one of its extremities.
Let $\Iint$ and $\Itar$ be respectively the source and target independent sets of size $k$.
If $G$ contains at most $(\fc(p)+1)^{p+1} \cdot (2k+1)$ vertices, then the instance is already linear in $k$. 
Hence, we can assume that $G$ contains more than $(\fc(p)+1)^{p+1} \cdot (2k+1)$ vertices. 
We prove that there is an equivalent instance on an induced subgraph of $G$ with fewer vertices.

\paragraph{ Refinement of the partition.}
Let $X_0 := \Iint \cup \Itar \cup \{ r_0 \}$ where $r_0$ is a vertex associated with the root of $\PP$. 
We will construct by induction a sequence of special sets $(X_i)_{i \ge 0}$ of vertices  whose sizes are linear in $k$ and such that $X_i \subseteq X_j$ if $i \geq j$ and every bag of $\cP$ contains at least $i$ vertices of $X_i$. Initially, every bag indeed contains at least $0$ vertex of $X_0$. We now repeat the following operation for $i$ from $1$ to $p+1$ to create $X_{i}$ from $X_{i-1}$:
\begin{itemize}
    \item If every $X_i$-slice has an ordinary cover of size at most $\fc(p)$, then we add the union of these covers to $X_i$ to form $X_{i+1}$. The number of $X_i$-slices being at most $|X_i|$, we add at most $\fc(p) \cdot |X_i|$ vertices in $X_{i+1}$ and then $|X_{i+1}| \le (\fc(p)+1) \cdot |X_i| \le (\fc(p)+1)^i\cdot |X_0|$. Since we added these ordinary covers to the set of special vertices, every bag (that contained at least one ordinary vertex) contains at least one more special vertex. 
    \item  Otherwise, there exists an $X_i$-slice $\Q$ which does not admit any ordinary cover of size $\fc(p)$. We stop the algorithm and will prove that there exists a private vertex of $\Q$ which can be removed from the graph without modifying the existence of a transformation from $\Iint$ into $\Itar$. 
\end{itemize}
If the algorithm does not stop using the second item, all the vertices belong to $X$ at the end of the algorithm and then the total size of $G$ is at most $(\fc(p)+1)^{p+1} \cdot |X_0| \leq (\fc(p)+1)^{p+1} \cdot (2k+1)$, which contradicts the assumption on the order of $G$.
So, from now on, we will assume that the algorithm stops at the second item, for some $0 \leq q \leq p$ such that some $X_q$-slice $\Q$ does not admit any ordinary cover of size at most $\fc(p)$, that is, $\cn_{X_q}(\Q) > \fc(p)$.

\paragraph{Removal of a vertex. }  
We want to prove that we can remove at least one vertex of $\Ui(\Q)$ to obtain an equivalent instance of $\TJISR$. 
Deleting a vertex cannot transform a no-instance into a yes-instance. 
So we can assume that $(G, \Iint, \Itar)$ is a yes-instance.
Let $\sR$ be a sequence of token jumps from $\Iint$ to $\Itar$. 
If the transformation never uses a private vertex of $\Q$, again, the removal of any private vertex of $\Q$ leaves the transformation $\sR$ unchanged. 
So we can assume that the sequence $\sR$ places a token on some private vertex of $\Q$ at least once.

Let $W \subseteq \Ui(\Q)$ be a subset of private vertices of $\Q$, and $\Q_A$ the subset of nodes of $\Q$ whose bag intersects $W$. 
The \emph{weight} of $W$, denoted by $w(W)$, is defined as the maximum between $\fd(p)$ and $\cn_{X_q}(\Q_W)$. 
Hence, the weights are floored at $\fd(p)$, and $W$ weights more than this floor, then $W$ admits a minimum ordinary cover of size larger than $\fd(p)$.

Note that, since $X(\Q)$ is contained in the bag of the root of $\Q$, and $\Q$ is a subpath of the path-decomposition, the private vertices of $\Q$ can be partitioned into at most $2^{p}$ non-empty neighborhood classes of $X_q$.
We sort the non-empty classes $V_1, \dots, V_\ell$ of $X_q$ in $\Ui(\Q)$ by increasing weight where $\ell \leq 2^{p}$. 
By convention, we set $V_0$ as the empty set. 

To find an irrelevant vertex, we first need to prove that there exists a class $V_j$ that stays large even if we remove all its vertices that are adjacent to classes of smaller weight. 
In particular, we will show in \Cref{clm:idep_from_J} that this boils down to proving that the weight of $V_j$ is much larger than the wingspan of every vertex, which is at most $3(j-1)\cdot w(V_{j-1})$. 
Using that $\cQ$ has a large covering number so at least one class must also have a large one, we prove the following: 

\begin{restatable}{lemma}{gaptypes}\label{lem:gap_types}
    There exists $0 < j \leq \ell$ such that $w(V_j) > 3j \cdot w(V_{j-1})$. 
\end{restatable}

\begin{proof}
    Assume by contradiction that, for every $0 < j \leq \ell$, we have that $w(V_{j}) \leq 3j \cdot w(V_{j-1})$.
    Let $0 < j \leq \ell$. Then, we have that: 
    \[ w(V_j) \leq 3^j \cdot j! \cdot w(V_0) \leq 3^j \cdot j! \cdot \fd(p) \leq  3^{\ell} \cdot \ell! \cdot \fd(p). \]
    Let $\A_j$ be the set of nodes of $\Q$ whose bag intersects $V_j$. 
    By definition of the weights, there exists a subset $Z_j$ of $U[\Q]$ of size at most $w(V_j)$ that covers $\A_j$.
    Let $Z := \left(\bigcup_{j= 1}^{\ell}Z_j \right) \cup \{ v_L, v_R \} \subseteq U[\Q]$, where $v_L$ and $v_R$ are the anchors of $\Q$.
    By construction of the $\A_j$'s and the $Z_j$'s, $Z$ covers the union of the $\A_j$'s, that is, all nodes of $\Q$ whose bag contains a private vertex.
    By construction of the anchors, $Z$ also covers all nodes of $\Q$ whose bag contains a border vertex.
    Thus, $Z$ is an ordinary cover of $\Q$.
    Hence, we have a contradiction on the ordinary covering number of $\Q$:
    \begin{align*}
     \cn_{X_q}(\Q) &\leq |Z|  \leq \left| \bigcup\nolimits_{j=1}^{\ell} Z_j \right| \cup |\{v_L,v_R\}|  \leq \ell \cdot 3^\ell \cdot \ell! \cdot \fd(p) + 2 \\
     &\leq 2^{p} \cdot 3^{2^{p}} \cdot (2^{p})! \cdot \fd(p) + \fb(p, \nu_p) \leq \fc(p)   \qedhere
    \end{align*}
\end{proof}

Let $b$ be the minimum index such that $b>0$ and $w(V_b) > 3b \cdot w(V_{b-1})$.
We say $V_i$ is a \emph{small class} if $i<b$, and is a \emph{big} class otherwise.
We denote by $V_b^+ := \bigcup_{j\geq b}V_j$ the union of the big classes. The goal is to prove that we can safely remove a vertex of a big class without modifying the existence of a transformation from $\Iint$ to $\Itar$.

\begin{lemma}\label{lem:vb+}
Let $x$ be a vertex of $V_b^+$.
$(G,\Iint,\Itar)$ and $(G':=G - x, \Iint,\Itar)$ are equivalent. 
\end{lemma}

\begin{proof}
If no independent set in the transformation $\sR$ from $\Iint$ to $\Itar$ contains a vertex in $V_b^+$, then the removal of any vertex of $V_b^+$ (in particular $x$) does not affect the existence of $\sR$.
So we can assume from now on that an independent set of $\sR$ has a token on a vertex of $V_b^+$ at least once.
The goal of the rest of the proof is to transform both $\Iint$ and $\Itar$ into independent sets $J_s$ and $J_t$ on which we can apply \Cref{lem:yesinstance}, i.e. such that the $0$-class of $J_s \cup J_t$ has size at least $\fb(p, \nu_p)$.

\medskip

Let $J^*$ be the first independent set of $\sR$ that has a token on a vertex $v^*$ of a big class, and let $J$ be the independent set of $\sR$ that precedes $J^*$.
We have that $J^* := J \cup \{ v^* \} \setminus \{ v \}$ for some $v$. 
Let $V_r$ be the class of $v^*$.
Note that, by definition of $J$, a vertex of $J$ associated with $\Q$ is either in $X_q$, or in a small class, or a border vertex.

\begin{restatable}{claim}{idepJ}\label{clm:idep_from_J}
    There exists an independent set $I_r$ in $V_r \setminus \{x\}$ of size $p+2$ such that $I_r \cup (J \setminus \{v \})$ is an independent set.
\end{restatable}

\begin{claimproof}
By assumption on $b$, there exists an ordinary cover $Z^-$ of all the nodes of $\Q$ whose bag intersects a small class of size at most $\sum_{j=1}^{b-1} w(V_j) \leq (b-1) \cdot w(V_{b-1})$.
(Note that, for $b=1$, $Z^-$ is empty, so the inequality is still true). 
The union $Z$ of all the wingspans of vertices in $Z^-$ plus the two anchors of $\Q$ covers all the nodes of $\Q$ whose bag contains either a vertex of a small class, or a border vertex. Also, $Z$ has size at most $3|Z^-|+4$.
Let $W_r$ be the subset of vertices in $V_r$ which do not share a bag with a vertex of $Z^-$, nor the anchors (see \Cref{fig:pw_kernel}). 
Since the union of $Z$ and an ordinary cover of $W_r$ forms an ordinary cover of $V_r$, and by assumption on $r$, we have that:
\begin{align*}
    w(W_r)\  &\geq\ w(V_r) - |Z|  \geq\  w(V_r) - 3|Z^-| - 4 >\ 3b \cdot  w(V_{b-1}) - 3(b-1) \cdot w(V_{b-1}) -4 \\
    &> \ 3 \cdot w(V_{b-1}) - 4 > \  3 \cdot \fd(p) - 4
\end{align*}
By definition of weight, we have that $\cn_{X_q}(\Q_{W_r}) \geq 3 \cdot \fd(p)-3$.
By \Cref{lem:cover_pw}, $W_r$ contains an independent set $I_r$ of size at least $\lfloor (3 \cdot \fd(p) - 3) /2\rfloor> p+1$ that does not contain $x$.

To conclude, we prove the union of $(J \setminus \{ v \})$ and $I_r$ forms an independent set.
Recall that a vertex of $J$ associated with $\Q$ is either in $X_q$, or in a small class, or a border vertex. 
By construction of $W_r$, the vertices of $I_r$ do not share bags with vertices in small classes, nor with border vertices.
In particular, the vertices of $I_r$ are not adjacent to vertices in small classes, nor to border vertices.
Moreover, by definition of $V_r$ and $v^*$, the vertices of $I_r$ are private and in the same class as $v^*$, so their neighborhoods in $X_q$ are the same, and are included in the neighborhood of $v^*$ in $X_q$. So no vertex of $I_r$ is adjacent to $(J \setminus \{ v\}) \cap X_q$.
Hence, $I_r \cup (J \setminus \{ v \})$ is an independent set, which concludes the proof. 
\end{claimproof}

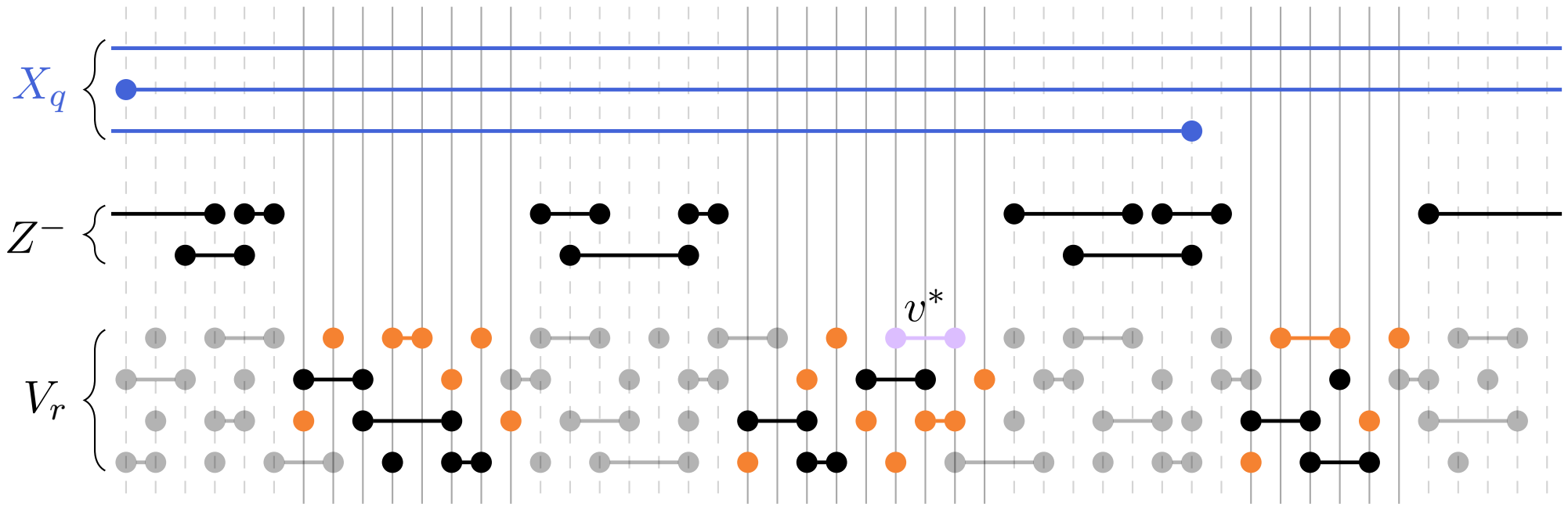
\begin{figure}[ht]
    \centering
 \begin{tikzpicture}[ecol/.append style={line width=.9}, vcol/.append style={scale=0.7}]
    
    \def\L{0.5}
    \def\W{0.35} 
    
    \def\N{25}

    \foreach \x in {2,...,7}{
        \draw[\colora!50, thin, dashed] (\L*\x/2, 10*\W) -- (\L*\x/2, -2*\W);
    }

    \foreach \x in {8,...,15}{
        \draw[\colora, thin] (\L*\x/2, 10*\W) -- (\L*\x/2, -2*\W);
    }

    \foreach \x in {16,...,22}{
        \draw[\colora!50, thin, dashed] (\L*\x/2, 10*\W) -- (\L*\x/2, -2*\W);
    }

    \foreach \x in {23,...,31}{
        \draw[\colora, thin] (\L*\x/2, 10*\W) -- (\L*\x/2, -2*\W);
    }

    \foreach \x in {32,...,39}{
        \draw[\colora!50, thin, dashed] (\L*\x/2, 10*\W) -- (\L*\x/2, -2*\W);
    }

    \foreach \x in {40,...,45}{
        \draw[\colora, thin] (\L*\x/2, 10*\W) -- (\L*\x/2, -2*\W);
    }

    \foreach \x in {46,...,50}{
        \draw[\colora!50, thin, dashed] (\L*\x/2, 10*\W) -- (\L*\x/2, -2*\W);
    }

    \node[vcol=3/] (s1L) at (1*\L, 8*\W) {};
    \coordinate (s1R) at (25.25*\L, 8*\W);
    \draw[ecol=3] (s1L) -- (s1R);
    
    \coordinate (s2L) at (.75*\L, 7*\W) {};
    \node[vcol=3/] (s2R) at (19*\L, 7*\W) {};
    \draw[ecol=3] (s2L) -- (s2R);

    \coordinate (s4L) at (.75*\L, 9*\W);
    \coordinate (s4R) at (25.25*\L, 9*\W);
    \draw[ecol=3] (s4L) -- (s4R);

    \node[vcol=0/] (o3aL) at (3*\L, 5*\W) {}; \node[vcol=0/] (o3aR) at (3.5*\L, 5*\W) {}; \draw[ecol=0] (o3aL) -- (o3aR);
    \node[vcol=0/] (o3bL) at (8*\L, 5*\W) {}; \node[vcol=0/] (o3bR) at (9*\L, 5*\W) {}; \draw[ecol=0] (o3bL) -- (o3bR);
    \node[vcol=0/] (o3cL) at (10.5*\L, 5*\W) {}; \node[vcol=0/] (o3cR) at (11*\L, 5*\W) {}; \draw[ecol=0] (o3cL) -- (o3cR);
    \node[vcol=0/] (o3dL) at (16*\L, 5*\W) {}; \node[vcol=0/] (o3dR) at (18*\L, 5*\W) {}; \draw[ecol=0] (o3dL) -- (o3dR);
    \node[vcol=0/] (o3eL) at (18.5*\L, 5*\W) {}; \node[vcol=0/] (o3eR) at (19.5*\L, 5*\W) {}; \draw[ecol=0] (o3eL) -- (o3eR);

    \coordinate (o4aL) at (.75*\L, 5*\W) {}; \node[vcol=0/] (o4aR) at (2.5*\L, 5*\W) {}; \draw[ecol=0] (o4aL) -- (o4aR);
    \coordinate (o4bL) at (25.25*\L, 5*\W) {}; \node[vcol=0/] (o4bR) at (23*\L, 5*\W) {}; \draw[ecol=0] (o4bL) -- (o4bR);

    \node[vcol=0/] (o5aL) at (2*\L, 4*\W) {}; \node[vcol=0/] (o5aR) at (3*\L, 4*\W) {}; \draw[ecol=0] (o5aL) -- (o5aR);
    \node[vcol=0/] (o5bL) at (8.5*\L, 4*\W) {}; \node[vcol=0/] (o5bR) at (10.5*\L, 4*\W) {}; \draw[ecol=0] (o5bL) -- (o5bR);
    \node[vcol=0/] (o5cL) at (17*\L, 4*\W) {}; \node[vcol=0/] (o5cR) at (19*\L, 4*\W) {}; \draw[ecol=0] (o5cL) -- (o5cR);

    \node[vcol=0/, opacity=.3] (L2_1) at (1.5*\L, 2*\W) {};
    \node[vcol=0/, opacity=.3] (L2_2L) at (2.5*\L, 2*\W) {}; \node[vcol=0/, opacity=.3] (L2_2R) at (3.5*\L, 2*\W) {}; \draw[ecol=0, opacity=.3] (L2_2L) -- (L2_2R);
    \node[vcol=2/] (L2_3) at (4.5*\L, 2*\W) {};
    \node[vcol=2/] (L2_4L) at (5.5*\L, 2*\W) {}; \node[vcol=2/] (L2_4R) at (6*\L, 2*\W) {}; \draw[ecol=2] (L2_4L) -- (L2_4R);
    \node[vcol=2/] (L2_5) at (7*\L, 2*\W) {};
    \node[vcol=0/, opacity=.3] (L2_6L) at (8*\L, 2*\W) {}; \node[vcol=0/, opacity=.3] (L2_6R) at (9*\L, 2*\W) {}; \draw[ecol=0, opacity=.3] (L2_6L) -- (L2_6R);
    \node[vcol=0/, opacity=.3] (L2_7) at (10*\L, 2*\W) {};
    \node[vcol=0/, opacity=.3] (L2_8L) at (11*\L, 2*\W) {}; \node[vcol=0/, opacity=.3] (L2_8R) at (12*\L, 2*\W) {}; \draw[ecol=0, opacity=.3] (L2_8L) -- (L2_8R);
    \node[vcol=2/] (L2_9) at (13*\L, 2*\W) {};
    \node[vcol=1/] (L2_10L) at (14*\L, 2*\W) {}; \node[vcol=1/] (L2_10R) at (15*\L, 2*\W) {}; \draw[ecol=1] (L2_10L) -- (L2_10R) node [midway, above] {$v^*$};
    \node[vcol=0/, opacity=.3] (L2_11) at (16*\L, 2*\W) {};
    \node[vcol=0/, opacity=.3] (L2_12L) at (17*\L, 2*\W) {}; \node[vcol=0/, opacity=.3] (L2_12R) at (18*\L, 2*\W) {}; \draw[ecol=0, opacity=.3] (L2_12L) -- (L2_12R);
    \node[vcol=0/, opacity=.3] (L2_13) at (19.5*\L, 2*\W) {};
    \node[vcol=2/] (L2_14L) at (20.5*\L, 2*\W) {}; \node[vcol=2/] (L2_14R) at (21.5*\L, 2*\W) {}; \draw[ecol=2] (L2_14L) -- (L2_14R);
    \node[vcol=2/] (L2_15) at (22.5*\L, 2*\W) {};
    \node[vcol=0/, opacity=.3] (L2_16L) at (23.5*\L, 2*\W) {}; \node[vcol=0/, opacity=.3] (L2_16R) at (24.5*\L, 2*\W) {}; \draw[ecol=0, opacity=.3] (L2_16L) -- (L2_16R);

    \node[vcol=0/, opacity=.3] (L1_1L) at (1*\L, 1*\W) {}; \node[vcol=0/, opacity=.3] (L1_1R) at (2*\L, 1*\W) {}; \draw[ecol=0, opacity=.3] (L1_1L) -- (L1_1R);
    \node[vcol=0/, opacity=.3] (L1_2) at (3*\L, 1*\W) {};
    \node[vcol=0/] (L1_3L) at (4*\L, 1*\W) {}; \node[vcol=0/] (L1_3R) at (5*\L, 1*\W) {}; \draw[ecol=0] (L1_3L) -- (L1_3R);
    \node[vcol=2/] (L1_4) at (6.5*\L, 1*\W) {};
    \node[vcol=0/, opacity=.3] (L1_5L) at (7.5*\L, 1*\W) {}; \node[vcol=0/, opacity=.3] (L1_5R) at (8*\L, 1*\W) {}; \draw[ecol=0, opacity=.3] (L1_5L) -- (L1_5R);
    \node[vcol=0/, opacity=.3] (L1_6) at (9.5*\L, 1*\W) {};
    \node[vcol=0/, opacity=.3] (L1_7L) at (10.5*\L, 1*\W) {}; \node[vcol=0/, opacity=.3] (L1_7R) at (11*\L, 1*\W) {}; \draw[ecol=0, opacity=.3] (L1_7L) -- (L1_7R);
    \node[vcol=2/] (L1_8) at (12.5*\L, 1*\W) {};
    \node[vcol=0/] (L1_9L) at (13.5*\L, 1*\W) {}; \node[vcol=0/] (L1_9R) at (14.5*\L, 1*\W) {}; \draw[ecol=0] (L1_9L) -- (L1_9R);
    \node[vcol=2/] (L1_10) at (15.5*\L, 1*\W) {};
    \node[vcol=0/, opacity=.3] (L1_11L) at (16.5*\L, 1*\W) {}; \node[vcol=0/, opacity=.3] (L1_11R) at (17*\L, 1*\W) {}; \draw[ecol=0, opacity=.3] (L1_11L) -- (L1_11R);
    \node[vcol=0/, opacity=.3] (L1_12) at (18.5*\L, 1*\W) {};
    \node[vcol=0/, opacity=.3] (L1_13L) at (19.5*\L, 1*\W) {}; \node[vcol=0/, opacity=.3] (L1_13R) at (20*\L, 1*\W) {}; \draw[ecol=0, opacity=.3] (L1_13L) -- (L1_13R);
    \node[vcol=0/] (L1_14) at (21.5*\L, 1*\W) {};
    \node[vcol=0/, opacity=.3] (L1_15L) at (22.5*\L, 1*\W) {}; \node[vcol=0/, opacity=.3] (L1_15R) at (23*\L, 1*\W) {}; \draw[ecol=0, opacity=.3] (L1_15L) -- (L1_15R);
    \node[vcol=0/, opacity=.3] (L1_16) at (24*\L, 1*\W) {};

    \node[vcol=0/, opacity=.3] (L0_1) at (1.5*\L, 0*\W) {};
    \node[vcol=0/, opacity=.3] (L0_2L) at (2.5*\L, 0*\W) {}; \node[vcol=0/, opacity=.3] (L0_2R) at (3*\L, 0*\W) {}; \draw[ecol=0, opacity=.3] (L0_2L) -- (L0_2R);
    \node[vcol=2/] (L0_3) at (4*\L, 0*\W) {};
    \node[vcol=0/] (L0_4L) at (5*\L, 0*\W) {}; \node[vcol=0/] (L0_4R) at (6.5*\L, 0*\W) {}; \draw[ecol=0] (L0_4L) -- (L0_4R);
    \node[vcol=2/] (L0_5) at (7.5*\L, 0*\W) {};
    \node[vcol=0/, opacity=.3] (L0_6L) at (8.5*\L, 0*\W) {}; \node[vcol=0/, opacity=.3] (L0_6R) at (9.5*\L, 0*\W) {}; \draw[ecol=0, opacity=.3] (L0_6L) -- (L0_6R);
    \node[vcol=0/, opacity=.3] (L0_7) at (10.5*\L, 0*\W) {};
    \node[vcol=0/] (L0_8L) at (11.5*\L, 0*\W) {}; \node[vcol=0/] (L0_8R) at (12.5*\L, 0*\W) {}; \draw[ecol=0] (L0_8L) -- (L0_8R);
    \node[vcol=2/] (L0_9) at (13.5*\L, 0*\W) {};
    \node[vcol=2/] (L0_10L) at (14.5*\L, 0*\W) {}; \node[vcol=2/] (L0_10R) at (15*\L, 0*\W) {}; \draw[ecol=2] (L0_10L) -- (L0_10R);
    \node[vcol=0/, opacity=.3] (L0_11) at (16*\L, 0*\W) {};
    \node[vcol=0/, opacity=.3] (L0_12L) at (17.5*\L, 0*\W) {}; \node[vcol=0/, opacity=.3] (L0_12R) at (18.5*\L, 0*\W) {}; \draw[ecol=0, opacity=.3] (L0_12L) -- (L0_12R);
    \node[vcol=0/, opacity=.3] (L0_13) at (19*\L, 0*\W) {};
    \node[vcol=0/] (L0_14L) at (20*\L, 0*\W) {}; \node[vcol=0/] (L0_14R) at (21*\L, 0*\W) {}; \draw[ecol=0] (L0_14L) -- (L0_14R);
    \node[vcol=2/] (L0_15) at (22*\L, 0*\W) {};
    \node[vcol=0/, opacity=.3] (L0_16L) at (23*\L, 0*\W) {}; \node[vcol=0/, opacity=.3] (L0_16R) at (24.5*\L, 0*\W) {}; \draw[ecol=0, opacity=.3] (L0_16L) -- (L0_16R);

    \node[vcol=0/, opacity=.3] (Lm1_1L) at (1*\L, -1*\W) {}; \node[vcol=0/, opacity=.3] (Lm1_1R) at (1.5*\L, -1*\W) {}; \draw[ecol=0, opacity=.3] (Lm1_1L) -- (Lm1_1R);
    \node[vcol=0/, opacity=.3] (Lm1_2) at (2.5*\L, -1*\W) {};
    \node[vcol=0/, opacity=.3] (Lm1_3L) at (3.5*\L, -1*\W) {}; \node[vcol=0/, opacity=.3] (Lm1_3R) at (4.5*\L, -1*\W) {}; \draw[ecol=0, opacity=.3] (Lm1_3L) -- (Lm1_3R);
    \node[vcol=0/] (Lm1_4) at (5.5*\L, -1*\W) {};
    \node[vcol=0/] (Lm1_5L) at (6.5*\L, -1*\W) {}; \node[vcol=0/] (Lm1_5R) at (7*\L, -1*\W) {}; \draw[ecol=0] (Lm1_5L) -- (Lm1_5R);
    \node[vcol=0/, opacity=.3] (Lm1_6) at (8*\L, -1*\W) {};
    \node[vcol=0/, opacity=.3] (Lm1_7L) at (9*\L, -1*\W) {}; \node[vcol=0/, opacity=.3] (Lm1_7R) at (10.5*\L, -1*\W) {}; \draw[ecol=0, opacity=.3] (Lm1_7L) -- (Lm1_7R);
    \node[vcol=2/] (Lm1_8) at (11.5*\L, -1*\W) {};
    \node[vcol=0/] (Lm1_9L) at (12.5*\L, -1*\W) {}; \node[vcol=0/] (Lm1_9R) at (13*\L, -1*\W) {}; \draw[ecol=0] (Lm1_9L) -- (Lm1_9R);
    \node[vcol=2/] (Lm1_10) at (14*\L, -1*\W) {};
    \node[vcol=0/, opacity=.3] (Lm1_11L) at (15*\L, -1*\W) {}; \node[vcol=0/, opacity=.3] (Lm1_11R) at (16.5*\L, -1*\W) {}; \draw[ecol=0, opacity=.3] (Lm1_11L) -- (Lm1_11R);
    \node[vcol=0/, opacity=.3] (Lm1_12) at (17.5*\L, -1*\W) {};
    \node[vcol=0/, opacity=.3] (Lm1_13L) at (18.5*\L, -1*\W) {}; \node[vcol=0/, opacity=.3] (Lm1_13R) at (19*\L, -1*\W) {}; \draw[ecol=0, opacity=.3] (Lm1_13L) -- (Lm1_13R);
    \node[vcol=2/] (Lm1_14) at (20*\L, -1*\W) {};
    \node[vcol=0/] (Lm1_15L) at (21*\L, -1*\W) {}; \node[vcol=0/] (Lm1_15R) at (22*\L, -1*\W) {}; \draw[ecol=0] (Lm1_15L) -- (Lm1_15R);
    \node[vcol=0/, opacity=.3] (Lm1_16) at (23.5*\L, -1*\W) {};

    \draw[decorate, decoration={brace, amplitude=5pt, mirror}] 
                 ([xshift=-5pt, yshift=2pt]1*\L,9*\W) -- ([xshift=-5pt, yshift=-2pt]1*\L,7*\W)
                node[midway, left=5pt, font=\normalfont, text=\colorb] {$X_q$};

    \draw[decorate, decoration={brace, amplitude=5pt, mirror}] 
                 ([xshift=-5pt, yshift=2pt]1*\L,5*\W) -- ([xshift=-5pt, yshift=-2pt]1*\L,4*\W)
                node[midway, left=5pt, font=\normalfont] {$Z^-$};

    \draw[decorate, decoration={brace, amplitude=5pt, mirror}] 
                 ([xshift=-5pt, yshift=2pt]1*\L,2*\W) -- ([xshift=-5pt, yshift=-2pt]1*\L,-1*\W)
                node[midway, left=5pt, font=\normalfont] {$V_r$};
\end{tikzpicture}
\caption{The vertices of $X_q$, $Z^-$ and $V_r$ in the $X_q$-slice $\cQ$. Vertical lines represent nodes, and intervals correspond to vertices. The vertices of $W_r$ (contained in the plain vertical lines) cannot be adjacent to vertices of $Z^-$ or the anchors, and thus, vertices of $J \setminus \{v\}$. Since $W_r$ is large, it contains a large independent set $I_r$ (in \colnamed).  }
    \label{fig:pw_kernel}
\end{figure} 
\begin{claim}\label{clm:proj_from_J}
    We can transform $J$ into an independent set $J_s \subseteq (\Iint \setminus X(\Q)) \cup I_r$ in $G -x$.
\end{claim}
\begin{claimproof}
By \Cref{clm:idep_from_J}, it is possible to project the token on $v$ on a vertex of $I_r$ (instead of $v^*$). Then, we can, one by one, move all the tokens initially on $X(\Q)$ to $\Iint$ (since $|X(\Q)| \leq p+1 < |I_r|$).

Then we consider the transformation $\sR'$ from $J$ to $\Iint$ obtained from the converse of the transformation from $\Iint$ to $J$ in $\sR$. 
We apply $\sR'$ to all the tokens but the ones on $I_r$ (if at some point we are supposed to move a token that does not exist, we simply ignore the move). 
If, at some point of $\sR'$, a token has to be set on $X(\Q)$, since there are at least $|X(\Q)|+1$ tokens on $I_r$, we can instead project this token on a vertex on which there should be a token but on which there is none. 
\end{claimproof}

By symmetry, we can apply the same argument to the last independent set of $\sR$ that has a token on a vertex of a big class $V_d$ of $X_q$ where $d \geq b$. So, we have a transformation from $\Itar$ to a subset $J_t$ of $(\Itar \setminus X(\Q)) \cup I_d$ in $G-x$ where $I_d$ is an independent set of $V_d$ of size $p+2$.

To conclude, we want to apply \Cref{lem:yesinstance} on $J_s$ and $J_t$. Hence, we prove that the $0$-class of $J_s \cup J_t$ is larger than $\fb(p, \nu_p)$. 
In particular, since private vertices of $\Q$ cannot be adjacent to vertices of $J_s \cup J_t$ other than $I_r \cup I_d$, it suffices to prove that many private vertices of $\Q$ are non-adjacent to $I_r \cup I_d$.
The union $Z$ of all the wingspans of every vertex of $I_r \cup I_d$ plus the two anchors of $\Q$ covers all the nodes of $\Q$ whose bag contains either a border vertex or a vertex of $I_r \cup I_d$. 
Let $W$ be the set of private vertices of $\Q$ which do not share a bag with a vertex of $\I_r \cup I_d$ nor the anchors of $\Q$, and $\Q_W$ be the set of nodes of $\Q$ whose bag intersects $W$. 
By assumption on $\Q$, we have that:
\[
\cn_{X_q}(\Q_W) \geq \cn_{X_q}(\Q) - |Z| > \fc(p) - 3|I_d \cup I_r| - 4 \geq \fc(p) - 6(p+2) - 4 \geq \fb(p, \nu_p).
\]
Since $W$ is an ordinary cover of $\Q_W$, $W$ has size larger than $\fb(p, \nu_p)$.
        Since $W$ is included in the $0$-class of $J_s \cup J_t$, the non-neighborhood of $J_s \cup J_t$ is larger than $\fb(p, \nu_p)$.
By \Cref{lem:yesinstance}, we have that $(G':= G -x, J_s, J_t)$ is a yes-instance, which concludes the proof.
\end{proof}

We now have proved that we can remove $x$ to form an equivalent instance. So as long as $n(G) > (\fc(p)+1)^{p+1} \cdot (2k+1)$, we can find a vertex to remove in polynomial time. 
Thus, there exists an equivalent instance of size at most $(\fc(p)+1)^{p+1} \cdot (2k+1)$, which completes the proof.

\section{Additional definitions for treewidth}

In this section, we add the additional definitions and observations on the notions of slices for tree-decomposition. 

\paragraph{Rooted tree-decompositions.}
A tree-decomposition $(\TT, \B)$ is said to be \emph{rooted at $a$} if $\TT$ is rooted on the node $a$.
Let $\TT$ be a rooted tree-decomposition. 
For every vertex $v$ of $G$, the \emph{root of $v$ in $\TT$}, denoted by $R_v$, is the root of $\TT_v$ in $\TT$.
For a node $a$ of $\TT$, let us denote by $\TT_a$ the subtree of $\TT$ rooted on $a$. 
Hence, for a vertex $v$ of $G$, we have that $\TT_v \subseteq \TT_{R_v}$.

\begin{figure}[ht] 
    \centering
    \begin{subfigure}[c]{0.55\textwidth}
        \centering
  \begin{tikzpicture}[vcol/.append style={scale=1.5, draw=black}]

    \begin{scope}[xscale=.6,yscale=.9]
        
\node[vcol=3/] (v1) at (0, 0) {};
    
\node[v1] (v2) at (-4, -1.5) {};
    \node[vcol=1/] (v3) at (0, -1.5) {};
    \node[vcol=2/] (v4) at (4, -1.5) {};
    
\node[vcol=5/] (v5) at (-5, -3) {};
    \node[v1] (v6) at (-3, -3) {};
\node[v1] (v7) at (-1.5, -3) {};
    \node[v1] (v8) at (0, -3) {};
    \node[v1] (v9) at (1.5, -3) {};
\node[v1] (v10) at (3, -3) {};
    \node[v1] (v11) at (5, -3) {};
    
\node[v1] (v12) at (-5.5, -4.5) {};
    \node[v1] (v13) at (-4.5, -4.5) {};
\node[v1] (v14) at (-3, -4.5) {};
\node[v1] (v15) at (-1.5, -4.5) {};
\node[vcol=6/] (v155) at (0, -4.5) {};
\node[v1] (v16) at (3, -4.5) {};
\node[v1] (v17) at (5, -4.5) {};
    
\node[v1] (v18) at (-5.5, -6) {};
\node[vcol=4/] (v19) at (2.3, -6) {};
    \node[v1] (v20) at (3.7, -6) {};

\node[v1] (v21) at (3.7, -7.5) {};

\draw[edge] (v1) -- (v2);
    \draw[edge] (v1) -- (v3);
    \draw[edge] (v1) -- (v4);
    
\draw[edge] (v2) -- (v5);
    \draw[edge] (v2) -- (v6);
    \draw[edge] (v3) -- (v7);
    \draw[edge] (v3) -- (v8);
    \draw[edge] (v3) -- (v9);
    \draw[edge] (v4) -- (v10);
    \draw[edge] (v4) -- (v11);
    
\draw[edge] (v5) -- (v12);
    \draw[edge] (v5) -- (v13);
    \draw[edge] (v6) -- (v14);
    \draw[edge] (v7) -- (v15);
    \draw[edge] (v8) -- (v155);
    \draw[edge] (v10) -- (v16);
    \draw[edge] (v11) -- (v17);
    
\draw[edge] (v12) -- (v18);
    \draw[edge] (v16) -- (v19);
    \draw[edge] (v16) -- (v20);
    
\draw[edge] (v20) -- (v21);

    \end{scope}

    \def\R{11}
    \begin{pgfonlayer}{background}

        \node[draw=\colora,fit=(v15)(v9)(v1), fill=\colora!5, inner sep=12pt] (B1) {};

        \draw[dashed, \colore!80] \convexpath{v18, v12, v5,v13,v5,v12}{\R pt};
        \fill[\colore!15] \convexpath{v18, v12, v5,v13,v5,v12}{\R pt};

        \draw[dashed, \colord!80] \convexpath{v17, v11, v4, v10, v16, v20, v21,v20, v16, v10, v4, v11}{\R pt};
        \fill[\colord!15] \convexpath{v17, v11, v4, v10, v16, v20, v21,v20, v16, v10, v4, v11}{\R pt};

        \draw[dashed, \colorb!80] \convexpath{v14, v6, v2, v1, v2, v6}{\R pt};
        \fill[\colorb!15] \convexpath{v14, v6, v2, v1, v2, v6}{\R pt};

        \draw[dashed, \colorg] \convexpath{v3, v7, v15, v7, v3, v8, v3, v9}{\R pt};
        \fill[\colorg!35] \convexpath{v3, v7, v15, v7, v3, v8, v3, v9}{\R pt};

        \pgfmathsetmacro{\r}{\R*2.2}
        \node[circle, minimum width=\r pt, dashed, draw=\colorf!80, fill=\colorf!15] at (v19.center) {};      
        \node[circle, minimum width=\r pt, dashed, draw=\colorc!80, fill=\colorc!15] at (v155.center) {};

    \end{pgfonlayer}

    \end{tikzpicture}
    \end{subfigure}
    \begin{subfigure}[c]{0.4\textwidth}
        \centering
        \begin{tikzpicture}[scale=1,yscale=1.1, vcol/.append style={scale=1.5, draw=black}, 
                            bag/.style={draw,fill=white, circle , minimum width=2.2cm, minimum height=1.6cm, scale=.65, line width=1},
                           labell/.append style={font=\large}, ]

\node[bag, draw=\colorb, line width=1.8] (v1) at (0, 0) {};
            
\node[bag, draw=\colorg, line width=1.8] (v3) at (0, -1.5) {};
            
            \node[bag] (v7) at (-1.5, -3) {};
            \node[bag] (v8) at (0, -3) {};
            \node[bag] (v9) at (1.5, -3) {};
            
\node[bag] (v15) at (-1.5, -4.5) {};
\node[bag, draw=\colorc, line width=1.8] (v155) at (0, -4.5) {};

            \node[labell, text=\colorb] at ($(v1.center)+(-0.3,0)$) {$x_1$};
            \node[labell,] at ($(v1.center)+(0.15,0.25)$) {$u_1$};
            \node[labell] at ($(v1.center)+(0.15,-0.25)$) {$b_1$};

            \node[labell, text=\colorb] at ($(v3.center)+(-0.2,-0.25)$) {$x_1$};
            \node[labell, text=\colorg!80!black] at ($(v3.center)+(0.2,0.25)$) {$x_2$};
            \node[labell, text=\colorg!80!black] at ($(v3.center)+(0.2,-0.25)$) {$x_3$};
            \node[labell] at ($(v3.center)+(-0.2,0.25)$) {$b_1$};

            \node[labell] at ($(v7.center)+(-0.3,0)$) {$b_1$};
            \node[labell, text=\colorg!80!black] at ($(v7.center)+(0.15,0.25)$) {$x_2$};
            \node[labell] at ($(v7.center)+(0.15,-0.25)$) {$p_3$};

            \node[labell] at ($(v15.center)+(-0.2,-0.2)$) {$p_4$};
            \node[labell] at ($(v15.center)+(0.2,0.2)$) {$p_3$};

            \node[labell, text=\colorb] at ($(v8.center)+(-0.3,0)$) {$x_1$};
            \node[labell] at ($(v8.center)+(0.15,0.25)$) {$p_2$};
            \node[labell] at ($(v8.center)+(0.15,-0.25)$) {$b_2$};

            \node[labell] at ($(v9.center)+(-0.3,0)$) {$p_1$};
            \node[labell, text=\colorg!80!black] at ($(v9.center)+(0.15,0.25)$) {$x_2$};
            \node[labell] at ($(v9.center)+(0.15,-0.25)$) {$p_5$};

            \node[labell, font=\LARGE, text=\colorg!90!black] at (-1.8,-1.5) {$\S$};

            \node[labell, text=\colorb] at ($(v155.center)+(-0.2,0.25)$) {$x_1$};
            \node[labell, text=\colorc] at ($(v155.center)+(-0.2,-0.25)$) {$x_3$};
            \node[labell] at ($(v155.center)+(0.2,-0.25)$) {$u_2$};
            \node[labell] at ($(v155.center)+(0.2,0.25)$) {$b_2$};

            \coordinate (v2) at (-1.5, -.7);
            \coordinate (v4) at (1.5, -.7);

\draw[edge] (v1) -- (v3);
            \draw[edge] (v1) -- ($(v1)!0.6!(v2)$);
            \draw[edge, dashed] ($(v1)!0.6!(v2)$) -- (v2);
            \draw[edge] (v1) -- ($(v1)!0.6!(v4)$);
            \draw[edge, dashed] ($(v1)!0.6!(v4)$) -- (v4);
            
            \draw[edge] (v3) -- (v7);
            \draw[edge] (v3) -- (v8);
            \draw[edge] (v3) -- (v9);
            
\draw[edge] (v7) -- (v15);
            \draw[edge] (v8) -- (v155);

                \def\R{22}

        \begin{pgfonlayer}{background}

        \node[draw=\colora,fit=(v15)(v9)(v1), fill=\colora!5, inner sep=15pt] (B1) {};

            \draw[dashed, \colorg] \convexpath{v3, v7, v15, v7, v3, v8, v3, v9}{\R pt};
            \fill[\colorg!35] \convexpath{v3, v7, v15, v7, v3, v8, v3, v9}{\R pt};
        \end{pgfonlayer}
        \end{tikzpicture}    
    \end{subfigure}
  \caption{A tree from a tree-decomposition where the root of the vertices in $X$ are colored. On the left, the $X$-slices are highlighted depending on the colors of their root. On the right, a close-up to an $X$-slice $\S$ of special width $3$: the $x_i$'s are special vertices, the $b_i$'s are border vertices of $\S$, the $p_i$'s are private vertices of $\S$, and the $u_i$'s are ordinary vertices not associated with $\S$. }
        \label{fig:slice_def}
\end{figure}
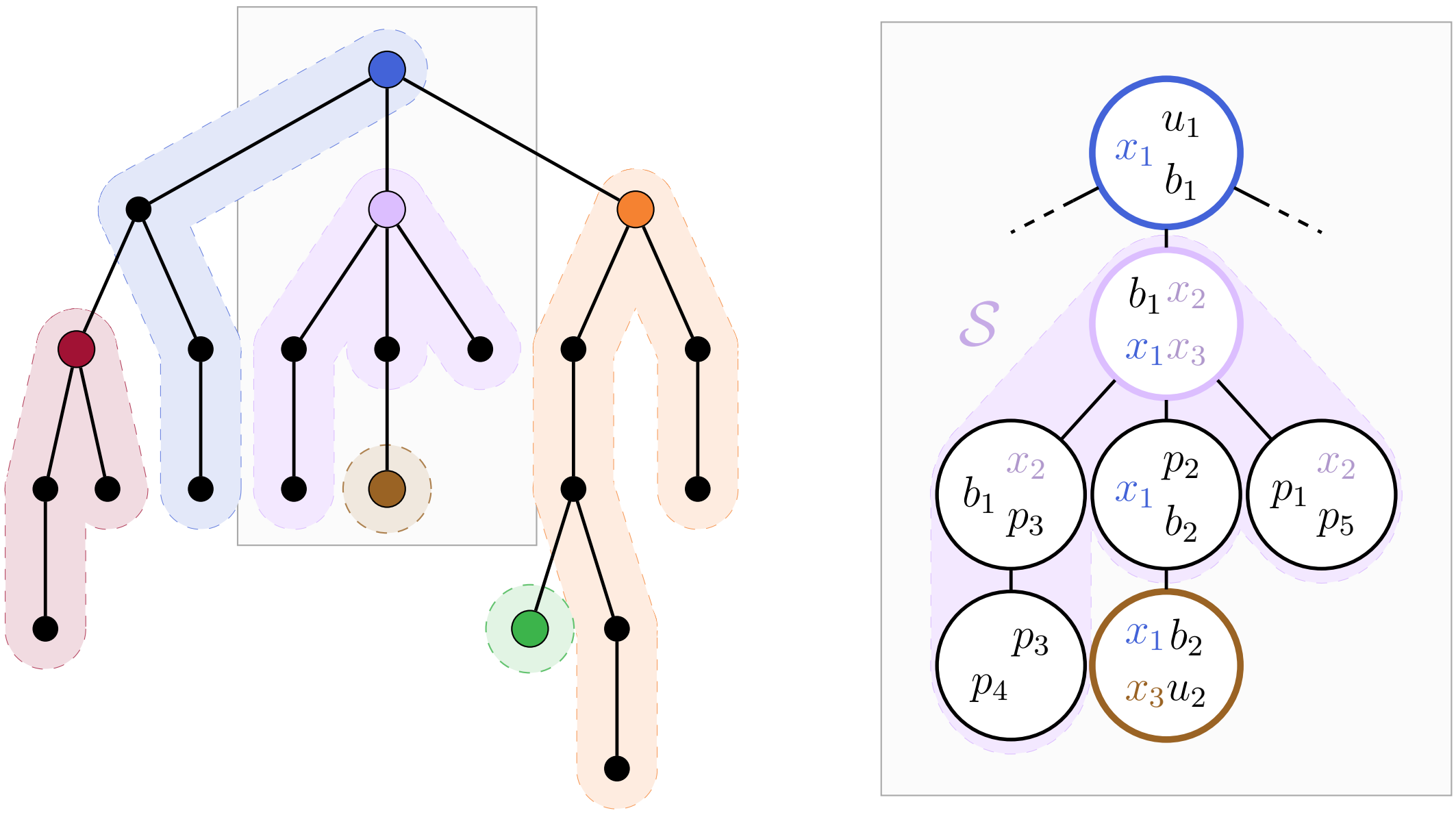

\paragraph{Slices.}
Let $(\B, \TT)$ be a rooted tree-decomposition of $G$ such that the bag of the root of $\TT$ contains a special vertex.
An \emph{$X$-slice $\S$} of $\TT$ is a maximal rooted subtree of $\TT$ such that its root $R$ is the unique node of $\S$ that is a root of a vertex in $X$, so its other nodes are not roots for any vertex in $X$.
Equivalently, if we denote by $R_X$ the union of the nodes $R_x$ for $x \in C$, an $X$-slice of $\TT$ is the connected component of $R_x$ in $\TT_{R_x} \setminus (R_X \setminus \{ R_x \})$ for some $x \in X$. See \Cref{fig:slice_def} for an illustration.

Likewise, the notions of special, private and border vertices of a slice are defined as in \Cref{subsec:defs}.

Let $t$ be the width of $(\B, \TT)$. 
Contrary to border vertices in path-decomposition, the number of border vertex of one slice is not bounded by a function of $t$. 
However, the total number of border vertices of all $X$-slices is at most $t \cdot |X|$ since the bag of each root $R$ contains at most $t$ ordinary vertices.

By construction of private vertices, the neighborhood in $X$ of a private vertex of an $X$-slice $\S$ is a subset of $X(\S)$, which has size at most $t+1$. 
Thus, we can bound the number of classes of $X$ in private vertices of~$\S$:
\begin{remark}\label{cor:class_intern}
    For an $X$-slice $\S$ of a tree-decomposition of width $t$, there are at most $2^{t+1}$ non-empty classes of $X$ in $\Ui(\S)$.
\end{remark}

\section{Bounded treewidth}\label{sec:tw}

This section is dedicated to the proof of the following theorem:

\begin{theorem}\label{thm:tw}
    $\TJISR$ admits a linear kernel on bounded treewidth graphs.
\end{theorem}

We first define several constants of use in the proof: let $\fa(t, \nu_t)$ and $\fb(t, \nu_t)$ be the constants given by \Cref{lem:yesinstance} for $t$-degenerate graphs, where $\nu_t$ is the maximum $1$-neighborhood complexity of graphs of pathwidth at most $t$.
We set:
\begin{align*}
    \fA(t) &:= 2(t+1)(t+2) + \fb(t, \nu_t),   & \fD(t) &:= 2^{(t+1)^2+1},  \\
     \fB(t) &:= (t+1) \cdot (2^{t+1} \cdot \fA(t)+1), & \fC(t) &:= 2 \cdot \fB(t)^{\fD(t)+1}.
\end{align*}
Note that $\fC(t) \geq \fa(t, \nu_t)$.

Let $G$ be a graph together with a tree-decomposition ($\TT, \cB)$  of width at most $t$.
Let $\Iint$ and $\Itar$ be respectively the source and target independent sets of size $k$, and let us root $\TT$ on a node that is a root of $\Iint \cup \Itar$.
If $G$ contains at most $\fC(t) \cdot k$ vertices, then the instance is already linear in the bounded treewidth. 
Hence, we can assume that $G$ contains more than $\fC(t) \cdot k$ vertices. 
We prove that there is an equivalent instance on an induced subgraph of $G$ with fewer vertices.

First, note that if $(G,\Iint, \Itar)$ is a no-instance, i.e. there is no transformation from $\Iint$ to $\Itar$ in $G$, then the removal of any vertex in $G$ cannot create a transformation in the resulting graph. 
Thus, for every vertex $x$ in $G \setminus (\Iint \cup \Itar)$, $(G-x, \Iint, \Itar)$ is also a no-instance.
Hence, from now on, we will assume that $G$ contains more than $\fC(t)\cdot k$ vertices and that $(G,\Iint, \Itar)$ is a yes-instance, that is, there is a transformation $\sR$ from $\Iint$ to $\Itar$ in $G$.

\subsection{Refinement of the partition}

For an $X$-slice $\S$, a neighborhood class of $X(\S)$ in $U[\S]$ is \emph{big} if it contains more than $(t+1)\cdot \fA(t)$ private vertices of $\S$, otherwise it is \emph{small}.

We show how we construct the sets of special vertices depending on these big and small classes.
Let $X_0 := \Iint \cup \Itar$. 
We will construct by induction a sequence of special sets $(X_i)_{i\geq 0}$ as follows:
\begin{itemize}
    \item[(1)] if an $X_i$-slice $\S$ only has big classes of $X_i(\S)$ in $U[\S]$, then $X_{i+1} = X_i$.
    \item[(2)] otherwise, we construct $X_{i+1}$ from $X_i$ by adding every border vertex of an $X_i$-slice, and every private vertex of an $X_i$-slice that is in a small class of $X_i$.
\end{itemize}

First, we bound the size of the sets of special vertices.

\begin{lemma}\label{lem:size_spe}
    For every $i \geq 0$, $|X_{i+1}| \leq \fB(t) \cdot |X_i|$. In particular, $|X_i| \leq \fB(t)^{i} \cdot |X_0|$.
\end{lemma}
\begin{proof}
Let $i \geq 0$.
If $(1)$ holds, then $X_{i+1} = X_i$ so the inequality holds.
Hence, we assume that we construct $X_{i+1}$ from $X_i$ by adding private vertices in small classes and border vertices.
For every $X_i$-slice $\S$, there are at most $2^{t+1}$ non-empty classes of $X_i(\S)$ in $U[\S]$.
Hence, for every $X_i$-slice $\S$, there are at most $2^{t+1} \cdot (t+1) \cdot \fA(t)$ private vertices of $\S$ that are in small classes of $X_i(\S)$ in $U[\S]$. 
Since the total number of border vertices of all $X_i$-slices is at most $t \cdot |X_i|$, we have that: 
\begin{align*}
|X_{i+1}| \ \leq& \  |X_i| + \sum_{\S \in Sl(X_i)}\partial U(\S) + \sum_{\S \in Sl(X_i)} \{ x \in \Ui(\S) \ | \ x \text{ in a small class of } X_i(\S) \text{ in } U[\S]\}  \\
            \leq& \ |X_i| + t \cdot |X_i| +  \sum_{\S \in Sl(X_i)}2^{t+1}\cdot (t+1) \cdot \fA(t) \\
            \leq& \ (t+1) \cdot (2^{t+1} \cdot \fA(t)+1) \cdot |X_i| \\
            \leq& \ \fB(t) \cdot |X_i| \\
            \leq& \ \fB(t)^{i+1} \cdot |X_0| \qedhere
\end{align*}
\end{proof}

Contrarily to the case of pathwidth, the algorithm may run for a number of steps not bounded by a function of the treewidth. However, we will prove that, if (1) does not hold after $\fD(t)$ steps, we can find an irrelevant vertex.

\subsection{Projection on \texorpdfstring{$I_\fD$}{Ir}}

To find an irrelevant vertex, we first prove the existence of a large independent set $I_\fD$, which we will use a ``buffer space'' to perform our transformation.

\begin{lemma}\label{lem:big_is}
   There exists an independent set $I_\fD$ of size at least $\fA(t) \cdot |X_\fD|$ that only contains private vertices of $X_\fD$-slices.
   In particular, for every $0 \leq i \leq \fD(t)$, $I_\fD$ is an independent set of size at least $\fA(t) \cdot |X_i|$ that only contains private vertices of $X_i$-slices.
\end{lemma}
\begin{proof}
    By \Cref{lem:size_spe}, we have that:
    \begin{align*}
        n(G) > \fC(t) \cdot k = 2 \cdot \fB(t)^{\fD+1} \cdot k \geq  \fB(t) \cdot \fB(t)^\fD \cdot |X_0| \geq (t+1) \cdot (\fA(t)+1) \cdot |X_\fD|.
    \end{align*}
    Since vertices are either special, border vertices or private vertices, and there are at most $t |X_\fD|$ border vertices of $X_\fD$-slices, the total number of private vertices of $X_\fD$-slices is at least:
    \begin{align*}
         (t+1) \cdot (\fA(t)+1) \cdot |X_\fD| - |X_\fD| - t \cdot |X_\fD| = (t+1) \cdot \fA(t) \cdot |X_\fD|
    \end{align*}Since $G$ has treewidth at most $t$, the standard greedy argument constructs an independent set $I_\fD$ of size at least $\fA(t) \cdot |X_\fD|$ that only contains private vertices of $X_\fD$-slices.
    Since $X_{i} \subseteq X_\fD$ for $0 \leq i \leq \fD(t)$,  $I_\fD$ has also size at least  $\fA(t) \cdot |X_i|$, and only contains private vertices of $X_i$-slices for $0 \leq i \leq \fD(t)$.
\end{proof}

Now that we have this large independent set, we exhibit a specific case where we can use it as a ``buffer space'', mimicking the proof of \Cref{lem:vb+}.

\begin{lemma}\label{lem:first_big}
    Let $\S$ be an $X_i$-slice of $\TT$ where $i \leq \fD$, and $v$ be the first vertex of $U[\S]$ on which a token is placed during $\sR$.
    Let $D$ be a set of private vertices of $\S$ whose neighborhood in $X_i$ is included in $N_{X_i}(v)$. 
    If $|D| > (t+1) \cdot \fA(t)$, then, for every private vertex $y$ of $\S$, there exists a transformation from $\Iint$ to a subset of $I_\fD$ in $G - y$.
\end{lemma}
\begin{proof}

    Let $J^*$ be the first independent set of $\sR$ that has a token on $v$, and let $J$ be the independent set that precedes $J^*$ in $\sR$.
    We have that $J := J^* \cup \{w \} \setminus \{ v \}$ for some $w$. 
    Note that, by definition of $J$, no ordinary vertex of $J$ is associated with $\S$, and that no vertex of $D$ is adjacent to a vertex of $J \setminus \{ w \}$.

    Let $y$ be a private vertex of $\S$ (possibly $v$).
    Since $D$ contains more than $(t+1)\cdot \fA(t)$ vertices, $D \setminus \{ y \}$ contains an independent set $I_D$ of size at least $\fA(t)$. Let us prove that there exists a transformation from $\Iint$ to a subset of $I_\fD$ in $G-y$. 
    By definition of $v$ and $J$, the transformation from $\Iint$ to $J$ in $\sR$ can be performed in $G-y$.

    \medskip
    
    Our goal is to prove that there exists a transformation from $J$ to a subset of $I_\fD$ in $G - y$. 

    \medskip

    \noindent

    First, suppose that $I_\fD \setminus U[\S]$ contains a subset $I^*$ of size $k$.
    Then, $I^*$ and $J$ form two independent sets of $G$ of size $k$ such that $D \setminus\{ y \}$ has size at least $\fb(t,\nu_t)$ and $|N[D] \cap (J \cup I^*)| \leq 1$. 
    By \Cref{lem:yesinstance}, we have a transformation from $J$ to $I^* \subseteq I_\fD$ in $G-y$.

    Hence, we can assume that $(I_\fD \cap I_D) \setminus y$ has size at least $(\fA(t) - 1)\cdot k$.
    Let $B$ be a subset of $I_\fD \setminus y$ of size $\fA(t)-1$. 
    Note then that $|I_D| > |B|$.\begin{claim}\label{cl:indep_from_Ir}
        There exists a subset $A$ of size $t+2$ of $I_D$ such that $B \setminus N[A]$ has size at least $\fb(t,\nu_t)$. \end{claim}
    \begin{claimproof}
    
    Assume by contradiction that no such subsets $A$ of $I_D$ exists.
    Let $A$ be a subset of $I_D$ of size $t+2$. 
    By assumption, $B \setminus N[A]$ contains less than $\fb(t, \nu_t)$ vertices, so $A$ has at least $\fA(t) - \fb(t, \nu_t) - (t+2) \geq 2t(t+2)$ neighbors in $B$.
    In particular, $|E(A,B)| \geq 2t(t+2)$.
    Summing over all subsets of $I_D$ of size $t+2$, it gives that:\begin{align*}
        |E(I_D, B)|  &\geq\  \frac{\underset{A \subseteq I_D, |A| = t+2}{\sum}|E(A,B)|}{\binom{|I_D|-1}{t+1}} \\
        &\geq\ \frac{\binom{|I_D|}{t+2} \cdot 2t(t+2)}{\frac{t+2}{|I_D|} \cdot \binom{|I_D|}{t+2}} \  \\
        &\geq\ 2 \cdot t \cdot  |I_D|  \\
        &>\ t \cdot |I_D \cup B|.
    \end{align*}
    (the denominator representing the number of times each edge is selected). 
    This contradicts that $G$ is $t$-degenerate.  
    \end{claimproof}

    Let $Z$ be a subset of $B \setminus N[A]$ of size $\fb(t, \nu_t)$.
    Using a similar method to \Cref{clm:proj_from_J}, we project the vertices of $X(\S)$ onto $A$.
\begin{claim}\label{cl:reverse}
We can transform $J$ into an independent set $I_A \subseteq (\Iint \setminus X(\S)) \cup A$ in $G- y$.
    \end{claim}
    \begin{claimproof}
    By construction of $I_D$, it is possible to project the token of $v$ onto a vertex of $A$ (instead of $v^*$). Then, we can, one by one, move all the tokens initially on $X(\S)$ to $A$ (since $|X(\S)| \leq t+1 < |A|$).
    
    Then we consider the transformation $\sR'$ from $J$ to $\Iint$ obtained from the converse of the transformation from $\Iint$ to $J$ in $\sR$. We apply this transformation to all the tokens but the ones on $A$ (if at some point we are supposed to move a token that does not exist, we simply ignore the move). 
    If, at some point of $\sR'$, a token has to be set on $X(\S)$, since there are at least $|X(\S)|+1$ tokens on $A$, we can instead project this token on a vertex on which there should be a token but on which there is none. 

    Note also that no token is placed on $y$ during the resulting transformation.
    \end{claimproof}

    Since $|I_\fD \setminus (Z \cup \{ y\})| \geq \fA(t) \cdot  |X_\fD| - \fb(t, \nu_t)- 1\geq k$, the set $I_\fD \setminus (Z \cup \{y \})$ has a subset $I^*$ of size $k$.
Observe that $Z$ is included in the $0$-class of $I_A$, so the $0$-class of $I_A \cup I^*$ is at least $\fb(t, \nu_t)$ in $G-y$.
    Since $n(G - y) > \fa(t,\nu_t) \cdot k$, we have a transformation from $I_A$ to $I^*$ in $G-y$ by \Cref{lem:yesinstance}.

    Thus, there exists a transformation from $J$ to $I^*$ (a subset of $I_\fD$) in $G-y$, which concludes the proof.
\end{proof}

In the rest of the proof, the goal is to reduce ourselves to cases where we can apply \Cref{lem:first_big}.

\subsection{A slice with only big classes}

In the case where $(1)$ holds for some $i\leq\fD(t)$, then it is easy to apply \Cref{lem:first_big}, and we can in fact prove that every private vertex of the slice with only big classes is irrelevant.  

\begin{lemma}\label{cor:all_bigs_classes}
    Let $\S$ be an $X_i$-slice of $\T$ where $i \leq \fD$. If every neighborhood classes of $X_i(\S)$ in $U[\S]$ is big, then for every vertex $u$ of $\Ui(\S)$, there exists a transformation from $\Iint$ to $\Itar$ in $G - u$.
\end{lemma}
\begin{proof}
    Let $u$ be a vertex of $\Ui(\S)$.
    If no token is placed on $u$ during the transformation $\sR$, then we can immediately conclude.
    Hence, we can assume that a token is placed on $u$ at least once during $\sR$.
    Since every class of $X_i(\S)$ in $U[\S]$ is big, then the first vertex $v$ of $U[\S]$ where a token is placed during $\sR$ is in a big class $C$ of $X_i(\S)$ in $U[\S]$. 
    In particular, the privates vertices of $C$ are included in the set $D$ of private vertices of $\S$ whose neighborhood is included in $N_{X_i(\S)}(v) \subseteq N_{X_i}(v)$.
    Thus $D$ has size more than $(t+1) \cdot \fA(t)$.
    Thus, we can apply \Cref{lem:first_big}, and have a transformation from $\Iint$ to a subset of $I_\fD$ in $G-u$.
    By symmetry of $\Iint$ and $\Itar$, we also have a transformation from $\Iint$ to a subset of $I_\fD$ in $G-u$ by \Cref{lem:first_big} (considering the first vertex of $U[\S]$ where a token is placed during the converse transformation of $\sR$). 
    Since a transformation between two subsets of a same independent set always exists, it concludes the proof.
\end{proof}

\subsection{Too many updates}

Thus, we can assume $(1)$ never holds for $i < \fD(t)$ and that we have constructed the special sets from $X_0$ to $X_{\fD+1}$ using only (2). 
Observe that:
\begin{align*}
    |X_{\fD+1}| \leq \fB(t)^{\fD+1}|X_0| \leq  2\cdot \fB(t)^{\fD+1}\cdot k = \fC(t) \cdot k < n(G).
\end{align*}
Hence, there is a vertex $u$ of $G$ that is not in $X_{\fD+1}$. 
By construction of $X_{\fD+1}$, $u$ is thus a private vertex of an $X_\fD$-slice $S_\fD$. By construction, there exists a sequence $\S_0, \dots, \S_\fD$ of slices such that $u$ is a private vertex of the $X_i$-slice $\S_i$. 

\medskip

Our goal is to prove that $u$ is irrelevant using \Cref{lem:first_big}, in particular by proving that we can transform both $\Iint$ and $\Itar$ into subsets of $I_\fD$ in $G-u$.

\medskip

If no token is placed on vertices of $U[\S_\fD]$ during $\sR$, then every vertex of $U[\S_\fD]$ (hence $u$) is irrelevant. 
Hence, we can assume that $\sR$ places at least one token on $U[\S_\fD]$.  
By construction of the $\S_i$'s, for every $0 \leq i \leq \fD(t)$, we have that $U[\S_\fD] \subseteq U[\S_i]$, so $\sR$ also places at least one token on $U[\S_i]$.

Let $W := (w_0, \dots, w_\fD)$ be the sequence of vertices such that, for every $0 \leq i \leq \fD(t)$, $w_i$ is the first vertex of $U[\S_i]$ where $\sR$ places a token.
Note that, for $i >j$, we have that $U[\S_i] \subseteq U[\S_j]$, so $w_j$ appears before $w_i$ during $\sR$, and also $w_{j}$ belongs to a big class of $X_{i}$ in $U[\S_{i}]$ (otherwise $w_j$ would have been added in $X_{i+1}$, and then would not be in $U[\S_{j}]$).
For every $0 \leq i \leq \fD(t)$, let $V_i$ be the set of private vertices of $\S_i$ whose neighborhood is included in $N_{X_i}(w_i)$. 
We will prove that we can apply \Cref{lem:first_big} to some $w_i$.

\begin{lemma} 
    There exists $0 \leq i \leq \fD(t)$ such that $|V_i| > (t+1) \cdot \fA(t)$.
\end{lemma}
\begin{proof}

Assume by contradiction that, for every $0\leq i \leq \fD(t)$, the set $V_i$ has size at most $(t+1) \cdot \fA(t)$. 
In particular, the class of $X_i(S_i)$ in $U[\S_i]$ whose neighborhood is $N_{X_i(\S_i)}(w_i)$ is small, thus $w_i$ is in $X_{i+1} \setminus X_i$.
Note that it also implies that the $w_j$'s are distinct.
We will find some $0 \leq j < i \leq \fD(t)$ such that $w_i$ is adjacent to at least $t+1$ vertices of $X_j$.
First, we will need the following:

\begin{claim}\label{cl:subseq}
For every $0 \leq i \leq \fD(t)$, there exists a subsequence $W_i :=( w_{q_1}, \dots, w_{q_{n_i}} )$ of $W$ of size $n_i$ such that every vertex of $W_i$ has at least $i$ neighbors in $X_{q_0}$ where $q_0 < q_1$, $n_{i+1} \geq n_{i}/2^{t+1} - 1$ and $n_0 = \fD(t)$.  
\end{claim}
\begin{claimproof}
    We prove the claim by induction for every $i \geq 0$. Note that, if at some point $n_i = 0$, the property is trivially true.
    Indeed, we can fix $W_i$ as an empty sequence and take any $0 \leq q_0 \leq \fD(t)$. So from now on, we will assume that $n_i> 0$. 

    For $i=0$, the property trivially holds since we can fix $q_0 = 0$ and $W_0 := ( w_1, \dots, w_\fD )$, and then every vertex of $W_0$ has at least $0$ neighbor in $X_0$.

    \medskip
    
    Let us now assume that $0 \leq i < \fD(t)$. We can assume by induction that there exists $W_i = (w_{q_1}, \dots, w_{q_{n_i}} )$ such that, for $\ell \leq n_i$, $w_{q_\ell}$ has at least $i$ neighbors in $X_{q_0}$ where $q_0 < q_1$.
    Recall that every vertex $w_{q_\ell}$ of $W_i$ is a private vertex of $\S_{q_0}$, and that there are more than $(t+1) \cdot \fA(t)$ private vertices of $\S_{q_0}$ that have the same neighborhood as $w_{j_\ell}$ in $X_{q_0}(\S_{q_0})$. Hence, there exist $m_i \geq |W_i|/2^{t+1}$ vertices of $W_i$ which have the same neighborhood in $X_{q_0}$, i.e., they belong to the same class $C$ of $X_{q_0}$ in private vertices of $\S_{q_0}$.
    
    Let $w_{j_0}, \dots, w_{j_{m_i - 1}}$ be these vertices. 
    Recall that, for $\ell \geq 1$, we have that $w_{j_\ell}$ belongs to a big class of $X_{j_0}(\S_{j_0})$ in $U[\S_{j_0}]$.
Hence, there are more than $(t+1) \cdot \fA(t)$ private vertices of $\S_{j_0}$ that have the same neighborhood as $w_{j_\ell}$ in $X_{j_0}(\S_{j_0})$.
    Since the set $V_{j_0}$ of private vertices of $\S_{j_0}$ whose neighborhood is included in $N_{X_{j_0}}(w_{j_0})$ has size at most $(t+1) \cdot \fA(t)$ (by assumption on the $V_i$'s), we thus have that the neighborhood of $w_{j_\ell}$ in $X_{j_0}$ is not included in $N_{X_{j_0}}(w_{j_0})$. Also, the neighborhood of the $w_{j_\ell}$'s are the same in $X_{q_0}$ by construction of $C$.
    Thus, for every $\ell \geq 1$, $w_{j_\ell}$ has a neighbor in $X_{j_0} \setminus X_{q_0}$.
    Hence, $W_{i+1} := (w_{j_1}, \dots, w_{j_{m_i - 1}} )$ is a subsequence of $W$ where $n_{i+1} := m_i - 1 \geq n_i/2^{t+1} - 1$ such that every vertex of $W_{i+1}$ has at least $(i+1)$ neighbors in $X_{j_0}$ where $j_0 < j_1$. This concludes the induction.
\end{claimproof}

In particular, for $i = t+1 \leq \fD(t)$, \Cref{cl:subseq} ensures that there exists a subsequence $W_{t+1} = (w_{q_1}, \dots, w_{q_{n_{t+1}}})$ of $W$ such that every vertex of $W_{t+1}$ has at least $t+1$ neighbors in $X_{q_0}$ for some $q_0 < q_1$.
We prove that $W_{t+1}$ is not empty:
\begin{align*}
    n_{t+1} \ \geq& \  \frac{n_t}{2^{t+1}} - 1 \\
            \ \geq& \  \frac{n_0}{2^{(t+1)^2}} - \sum_{j=0}^{t} \left( \frac{1}{2^{t+1}} \right)^j \\
            \ >& \  \frac{\fD(t)}{2^{(t+1)^2}} - 2 \\
            \ >& \ 0
\end{align*}
Thus, there exists a vertex $w_{q_1}$ that has at least $t+1$ neighbors in $X_{q_0}$ where $q_0 < q_1$.

By relabeling the indices, we hence have a vertex $w_i$ that is adjacent to at least $t+1$ vertices of $X_j$ where $j <i$.
Since $w_i$ is not in $X_i$, nor a border vertex of a $\S_j$ (otherwise, it would have been added to $X_{j+1} \subseteq X_i$), $w_i$ is a private vertex of $\S_i$, which is adjacent to $t+1$ vertices of $X_i$.
Since every vertex of $X_i$ that is contained in a bag of $\S_i$ is in the root of $\S_i$, the root of $w_i$ in $\T$ contains $w_i$ and its $t+1$ neighbors in $X_i$ which contradicts the width of $\T$.
\end{proof}

Hence, there exists $0 \leq i \leq \fD(t)$ such that the set $V_i$ has size more than $(t+1) \cdot \fA(t)$.
Since $u$ is a private vertex of $\S_\fD$, it is also a private vertex of $\S_i$.
Hence, we can transform $\Iint$ into a subset $J_s$ of $I_\fD$ in $G-u$ by \Cref{lem:first_big}.

By symmetry of $\Iint$ and $\Itar$, the same holds for the last vertices $y_0, \dots, y_\fD$ used in the $\S_i$'s during $\sR$. 
Hence, we can transform $\Itar$ into a subset $J_t$ of $I_\fD$ in $G-u$. 
Since a transformation between two subsets of a same independent set always exists, it concludes the proof.

\section{\texorpdfstring{$K_{\ell,\ell}$}{Kll}-free graphs}\label{sec:Kll}

The goal of this section is to provide an alternative simple proof of a result of Bousquet, Mary and Parreau~\cite{BousquetMP17}: $\TJISR$ is FPT on $K_{\ell,\ell}$-free graphs. 

To prove it, we will need the following result which is a simpler and weaker version of \Cref{lem:yesinstance_upd} and will be enough to get a polynomial kernel for $K_\ell$-free graphs.

\begin{lemma}\label{lem:yesinstance_Kl}
 Let $G$ be a $K_t$-free graph and $\Iint,\Itar$ be two independent sets of size $k$ in $G$, both contained in some set $X$ of vertices.
 
 If $G$ contains a class $C$ of $X$ of size at least $k^t+1$ such that $C$ is adjacent to at most one vertex of $\Iint$ and one vertex of $\Itar$, then $(G \setminus u, \Iint, \Itar)$ is a yes-instance for any vertex $u \in C$. 
\end{lemma}
\begin{proof}
Let $u\in C$. Since $C\setminus\{u\}$ is $K_t$-free and has size at least $k^t$, then using the standard bound on the Ramsey number $R(k,t)<k^t$, $C\setminus\{u\}$ must contain an independent set $J$ of size $k$. Since $J$ has at most one neighbor in $\Iint$ (resp. $\Itar$), it is possible to project one by one the vertices of $\Iint$ (resp. $\Itar$) to $J$ in a greedy way, starting by moving the unique vertex of $N(J) \cap \Iint$ (resp. $N(J) \cap \Itar$) if it exists. This gives a transformation from $\Iint$ to $\Itar$ of length at most $2k$ in $G\setminus u$.
\end{proof}

Note that since $K_{2\ell}$ contains $K_{\ell,\ell}$ as a subgraph, every $K_{\ell,\ell}$-free graph is also $K_{2\ell}$-free and the previous result applies. We apply it inductively to bound the size of $r$-classes (or find irrelevant vertices). This approach will be extended in the next section to get a much smaller kernel, but will involve more technicalities and require more restrictions on the graphs. 

\begin{lemma}\label{lem:r+1_to_r}
For every $0\leq r \leq \ell$, there exist a function $f_{r,\ell}(k)=O_\ell(k^{3\ell-r})$ such that for every $K_{\ell,\ell}$-free graph $G$ and all independent sets $\Iint,\Itar$ of size $k$ both contained in a set $X$, the following holds. If $G$ contains an $r$-class (w.r.t. $X$) of size at least $f_{r,\ell}(k)$, then one can find an irrelevant vertex in $(G,\Iint,\Itar)$ in polynomial time.
\end{lemma}

\begin{proof}
We prove the statement by downward induction, starting with $r=\ell$. Since $G$ is $K_{\ell,\ell}$-free, each $\ell$-class has size less than $\ell$ hence one can define $f_{\ell,\ell}(k)=\ell$, which is indeed $O_\ell(1)$.

Assume that the result holds for $(r+1)$-classes. Let $f_{r,\ell}(k):=2k\cdot f_{r+1,\ell}(k)+k^{2\ell}+1$. We distinguish two cases. If a vertex $v\notin X$ has at least $f_{r+1,\ell}(k)$ neighbors in $C$, then we set $X'=X \cup \{ v \}$. In the partition of $G$ into classes of $X'$, the set $C\cap N(v)$ forms an $(r+1)$-class whose size is at least $f_{r+1,\ell}(k)$. So, by induction, we can find an irrelevant vertex in polynomial time.

So we can assume that all the vertices of $G$ have at most $f_{r+1,\ell}(k)$ neighbors in $C$. We claim that every vertex $u$ of $C$ is irrelevant. If no transformation exists in $G$ then none exists in $G':=G\setminus u$ and the removal of $u$ is correct. Similarly, if there is a transformation in $G$ which does not use any vertex of $C$, then the transformation still exists in $G \setminus u$. So we can assume that there is a transformation $\mathcal{R}$ containing a vertex of $C$. Let $\Iint'$ be the independent set just before the first independent set containing a vertex of $C$ in $\mathcal{R}$ and $\Itar'$ be the first independent set after the last independent set containing a vertex of $C$. (Note that since $u$ is in $C$, $u$ is not used in the transformation from $\Iint$ to $\Iint'$ nor from $\Itar'$ to $\Itar$).

Let us denote by $C'$ the set $C \setminus N(\Iint' \cup \Itar')$. By assumption on the size of the neighborhoods in $C$, $C'$ has size at least $k^{2\ell}+1$. Moreover, by construction, $\Iint'$ (resp. $\Itar'$) contains at most one vertex in $N(C) \cap X$ since otherwise it would not be possible to reach from $\Iint'$ (resp. $\Itar'$) an independent set containing a vertex of $C$ with only one token jump.

By~\Cref{lem:yesinstance_Kl} with $X'=\Iint' \cup \Itar'$, there exists a transformation from $\Iint'$ to $\Itar'$ in $G-u$. Since $u$ was not used in the transformation from $\Iint$ to $\Iint'$ and from $\Itar'$ to $\Itar$, a transformation still exists in $G \setminus u$, which ensures that every vertex of $C$ is irrelevant and completes the proof.
\end{proof}

As a direct corollary we have the following which improves the best bound of the kernel due to Bousquet, Mary, Parreau~\cite{BousquetMP17}:

\begin{theorem}\label{thm:Ktt}
    $\TJISR$ admits a kernel of size $O_\ell(k^{3\ell})$ on $K_{\ell,\ell}$-free graphs. 
\end{theorem}

\begin{proof}
    Let $X= \Iint \cup \Itar$. Iterating the previous lemma until no irrelevant vertex is found yields (in polynomial time) a graph $G$ where each $r$-class with $r<\ell$ has size at most $O_\ell(k^{3\ell-r})$. Since there are at most $(2k)^r$ $r$-classes, all of them must span at most $O_{\ell}(k^{3\ell})$ vertices. 
    
    Let us now count the remaining vertices. For each vertex $v$ such that $|N(v) \cap X|\geq \ell$, we arbitrarily choose a subset $S$ of $\ell$ vertices of $N(v) \cap X$ and assign $v$ to $S$. Each of the (at most) $(2k)^\ell$ choices of $S$ can only be associated with less than $\ell$ vertices since $G$ is $K_{\ell,\ell}$-free, therefore there are $O_\ell(k^\ell)$ vertices in the union of $r$-classes for $r\geq\ell$. 
    In total, $G$ has $O_\ell(k^{3\ell})$ vertices, which concludes.
\end{proof}

One can notice that since $K_t$-minor free graphs have chromatic number at most $O(f(t))$, we can use a similar proof to show that $K_{t,t}$-minor-free graphs admits a kernel of size $O(k^t)$.

\end{document}